\documentclass{article}
\usepackage{arxiv}
\usepackage[utf8]{inputenc}
\usepackage[T1]{fontenc}
\usepackage{amsmath,amssymb,graphicx,booktabs,array}
\usepackage{microtype}
\usepackage[numbers,sort&compress]{natbib}
\usepackage{url}
\usepackage[hidelinks]{hyperref}
\usepackage{caption}
\usepackage{placeins}
\usepackage{pdfpages}
\providecommand{\tightlist}{\setlength{\itemsep}{0pt}\setlength{\parskip}{0pt}}
\date{}
\renewcommand{\shorttitle}{M$^3$Sculptor: Automated Metamaterial Design}
\newcommand{\ShengSunEmail}{mgissh@t.shu.edu.cn}
\title{M\(^3\)Sculptor: A Knowledge-Driven Multimodal-Agent Framework for Automated Metamaterial Design}
\author{\begin{minipage}{0.96\textwidth}\centering
Qing Shang\(^{1}\), Menghuan Wang\(^{1}\), Yang Lu\(^{3}\), Qining Wang\(^{1}\), Yawen Fei\(^{1}\), Tong-Yi Zhang\(^{1,2,4,*}\), Sheng Sun\(^{1,2,*}\)\\[6pt]
\normalfont\footnotesize
\textsuperscript{1}Materials Genome Institute, Shanghai University, Shanghai 200444, China.\endgraf
\textsuperscript{2}Shanghai Frontier Science Center of Mechanoinformatics, Shanghai University,  Shanghai 200444, China.\endgraf
\textsuperscript{3}Department of Mechanical Engineering, The University of Hong Kong, Hong Kong, China.\endgraf
\textsuperscript{4}Guangzhou Municipal Key Laboratory of Materials Informatics, Advanced  Materials Thrust, Sustainable Energy and Environment Thrust, The Hong Kong University of Science and Technology (Guangzhou), Guangzhou 511400, China.\endgraf
\vspace{4pt}
\textsuperscript{*}Correspondence: \href{mailto:\ShengSunEmail}{\texttt{\ShengSunEmail}} (S.S.)
\end{minipage}}
\hypersetup{
 pdftitle={M³Sculptor: A Knowledge-Driven Multimodal-Agent Framework for Automated Metamaterial Design},
 pdfauthor={Qing Shang, Menghuan Wang, Yang Lu, Qining Wang, Yawen Fei, Tong-Yi Zhang, Sheng Sun},
 pdfsubject={cs.AI; cond-mat.mtrl-sci; physics.app-ph},
 pdfkeywords={Metamaterials, Large language models, Knowledge graphs, Finite element analysis}
}
\begin{document}
\maketitle
\begin{abstract}
Metamaterials can exhibit extraordinary properties beyond those of their constituent materials, yet traditional trial-and-error design limits the exploration of vast design spaces. Here, we present M\(^3\)Sculptor, a multi-agent framework for the automated design of mechanical metamaterials based on natural-language requirements and target properties. The framework integrates large language models and multimodal models to retrieve knowledge and structural images from published literature, reconstruct 3D candidate structures, and identify structures that meet target specifications through symmetry restoration, morphological operations, and computational homogenization. Systematic evaluation demonstrates that M\(^3\)Sculptor reconstructs architectures suitable for mechanical analysis from structural images in the literature. Symmetry restoration and morphological operations increase the success rate for target property matching within five rounds from 34.13\% to 83.25\% at an absolute tolerance of 0.01 (GPa for moduli and dimensionless for Poisson's ratio). By combining knowledge retrieval, structure reconstruction, and mechanical evaluation, M\(^3\)Sculptor achieves intelligent design of metamaterials.
\end{abstract}

\FloatBarrier

\section{Introduction}

\label{sec:introduction}

The design of materials with tailored mechanical properties has been a major goal of scientific inquiry for centuries, from ancient metallurgy to modern nanocomposites. Over the past decade, mechanical metamaterials have introduced new approaches to controlling mechanical properties through structural design. These engineered materials achieve properties beyond those of their constituent materials through carefully designed architectures rather than chemical composition~\citep{bertoldiFlexibleMechanicalMetamaterials2017}. By arranging structural elements across multiple length scales, from nanometers to millimeters, these architected materials can exhibit behaviors rarely found in nature that challenge classical intuition. These include negative Poisson's ratios, which cause lateral expansion under tension, negative stiffness, programmable multistability, compression--torsion coupling, and ultralight weight combined with exceptional specific strength comparable to that of aerospace alloys~\citep{zhengUltralightUltrastiffMechanical2014, zhangMechanicalMetamaterialsNegative2025, tanNegativeStiffnessMechanical2025, montazeriTwistingChiralMechanical2025, wangUnflatfoldableSquareTwistOrigami2025, heCrystallographicallyProgrammedKirigami2024}.

Achieving these mechanical properties requires exploring many candidate structures, and the growing number of design possibilities makes this exploration increasingly difficult~\citep{liuHighlyEfficientDiscovery2025}. Traditional approaches based on human intuition and experience are increasingly inadequate for exploring this vast design space. Conventional simulation-based design requires substantial time and computational resources to reveal the complex relationships between diverse structures and their mechanical performance. Even a simple cubic lattice parameterized only by strut thickness can produce a wide range of mechanical responses. Incorporating topology, connectivity, hierarchy, and multi-material composition makes systematic exploration of the possible structures even more difficult. A typical workflow involves developing a structural concept from domain knowledge, preparing a design sketch, constructing a computer-aided design (CAD) model, assigning material properties, performing finite element analysis (FEA), iterating based on the results, and ultimately fabricating and testing the design. Each design can require substantial time, severely limiting the exploration of novel architectures.

This challenge has motivated the development of artificial intelligence (AI)-driven design methods, which have achieved substantial progress in structure prediction and inverse design~\citep{zhangGenerativeInverseDesign2025, angDeepLearningbasedInverse2025, liuMechanicalPerformancePrediction2025}. A typical workflow constructs surrogate models from carefully sampled datasets to accelerate forward property prediction by several orders of magnitude, avoiding costly physical computations or experiments~\citep{chenAIaidedBiobjectiveOptimization2025, wangMachineLearningAccelerated2023}. When used as property evaluation functions, these surrogate models allow AI-based optimization algorithms, including Bayesian optimization and heuristic search, to rapidly identify structures that satisfy prescribed mechanical properties~\citep{hongDesignOptimization3D2025, dongStructuralOptimisationCrosschiral2022}. Generative models, including variational autoencoders, generative adversarial networks, and diffusion models, have been used to explore design spaces and discover novel architectures beyond conventional parameterizations~\citep{zhangNewInverseDesign2026, wangDatadrivenDiffusionGenerative2026, zhangDeepLearningbasedInverse2026, zhengAlgebraicLanguageModels2026}. Meanwhile, optimization algorithms ranging from Bayesian methods to evolutionary strategies and reinforcement learning can search high-dimensional parameter spaces for target properties.

Although these methods expand the range of structures that can be explored, many still predict or optimize properties using predefined or parameterized structural representations, an approach we refer to as structure-first design. This approach has two key limitations. First, structure is often treated as an abstract design variable disconnected from domain knowledge. Algorithms may therefore repeatedly search for structural mechanisms and design principles already reported in the scientific literature, while this knowledge remains scattered across unstructured publications and difficult to access through automated reasoning. Second, the transition from structural concepts to simulation can require substantial manual effort. Researchers must reconstruct 2D illustrations as 3D models, assign material properties, define boundary conditions, generate meshes, run FEA, and repeatedly evaluate candidate structural designs. Each step requires expertise and time, limiting exploration and potentially introducing inconsistencies. This disconnection makes it difficult to integrate knowledge retrieval, structural understanding, and physical verification into a workflow.

Connecting literature knowledge with structural design requires methods that can interpret and organize technical information, a task that large language models (LLMs) can support through semantic reasoning, cross-modal understanding, and knowledge integration~\citep{buehlerMechGPTLanguageBasedStrategy2024}. Incorporating structural information into materials LLMs can further improve property prediction and scientific reasoning~\citep{tangMultimodalLargeLanguage2026a}. However, LLMs alone are insufficient for scientific design. They may generate factual hallucinations, struggle with spatial reasoning in scientific tasks, and lack direct grounding in physical laws~\citep{dumitAIHallucinationsAre2025, huangSurveyHallucinationLarge2025, alamparaProbingLimitationsMultimodal2025}. A promising direction is therefore to integrate LLMs with structured knowledge representations, multimodal perception, and physics-based models, combining flexible AI reasoning with explicit scientific evidence and computational verification~\citep{zhangHallucinationMitigationRetrievalAugmented2025, luAgenticFrameworkAutonomous2025, tianMultiAgentFrameworkIntegrating2025, zhanUniMateUnifiedModel2025, asaiSynthesizingScientificLiterature2026}. This approach has shown value across several domains. SteelBERT enables steel property prediction from natural language~\citep{tianSteelDesignBased2025}, Perovskite-LLM improves the reliability of material recommendations by incorporating domain knowledge~\citep{liuPerovskiteLLMKnowledgeEnhancedLarge2025}, and Chemma supports reaction optimization without explicit quantum-chemical calculations~\citep{zhangLargeLanguageModels2025}. Together, these studies suggest that grounding LLMs in domain knowledge and physical principles can support more accurate, controllable, and scientifically meaningful reasoning about materials.

Recent scientific agents further illustrate the transition from standalone predictive models to scientific workflows that integrate tools and knowledge~\citep{miaoReimaginingResearchPapers2026, shiCollaborativeAgentTwo2026}. In computational fluid dynamics, OptMetaOpenFOAM uses LLMs to coordinate sensitivity analysis and parameter optimization from natural-language instructions, while PhyNiKCE demonstrates that enforcing constraints through neurosymbolic methods can improve the physical reliability of autonomous simulation agents~\citep{yuxuanLargeLanguageModelassisted2026, fanPhyNiKCENeurosymbolicAgentic2026}. In metamaterial discovery, METASYMBO combines language interpretation, structure generation, and property feedback to support language-guided design beyond purely numerical conditioning~\citep{chenMETASYMBOMultiAgentLanguageGuided2026}. However, translating literature knowledge into traceable candidate metamaterial structures with explicit structural representations suitable for physical analysis remains challenging, particularly when literature retrieval must be connected directly to structural images, 3D reconstruction, and physical evaluation.

\begin{figure}[htbp]
\centering
\includegraphics[width=\linewidth,height=0.64\textheight,keepaspectratio]{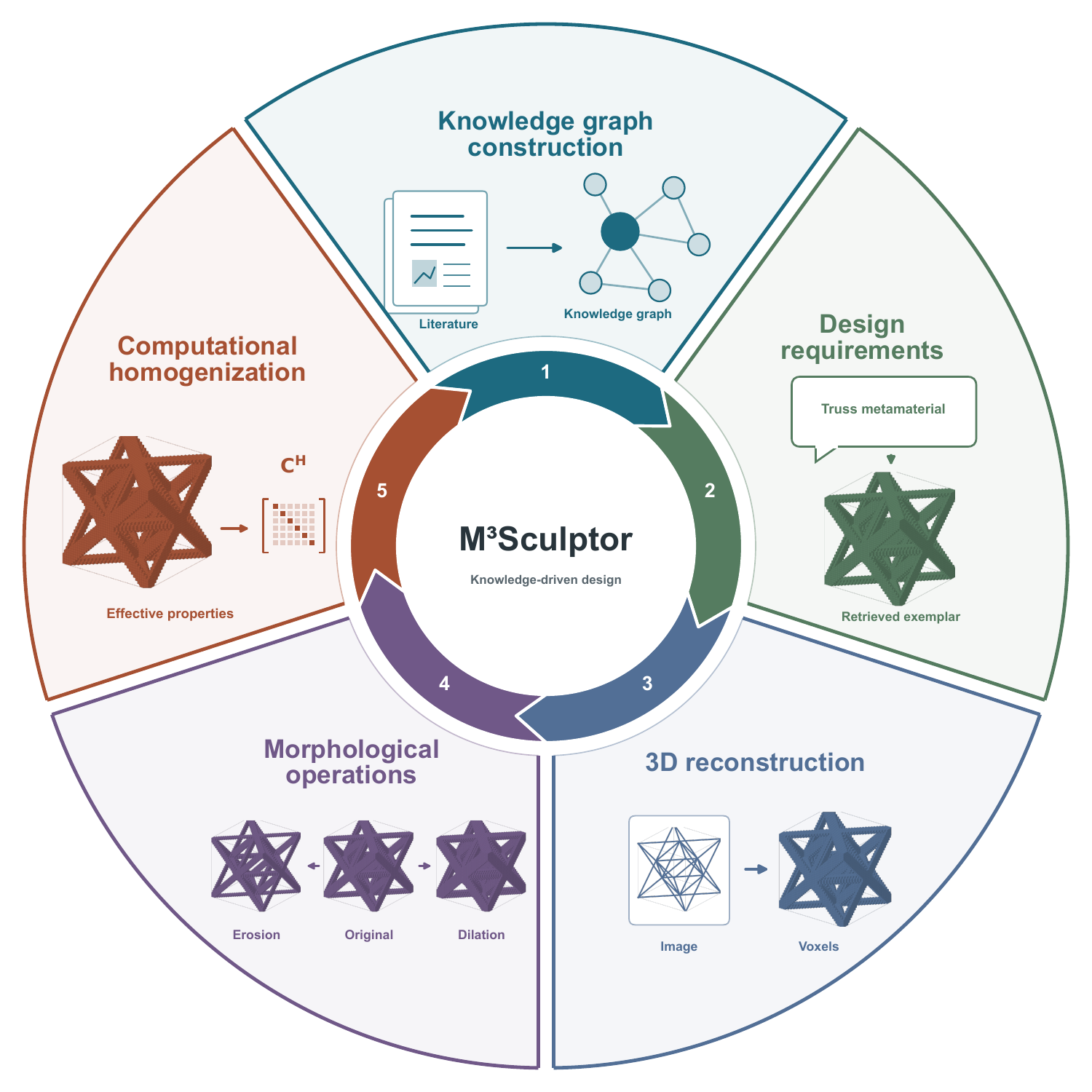}
\caption{Workflow of M\(^3\)Sculptor for knowledge-driven metamaterial design. The framework connects knowledge graph construction, design requirements, image-based 3D reconstruction, morphology-based optimization, and computational homogenization in a closed-loop design process.}
\label{fig:1}
\end{figure}

To connect literature retrieval with the reconstruction and evaluation of candidate structures, we present Mechanical MetaMaterials Sculptor (M\(^3\)Sculptor), a multi-agent framework that combines these steps for the automated design of mechanical metamaterials. M\(^3\)Sculptor integrates three connected layers: a Knowledge Layer that encodes structured domain knowledge from 3,272 publications into queryable knowledge graphs (KGs) and multimodal databases; a Structure Layer that converts 2D literature illustrations into 3D structures suitable for mechanical analysis through image-driven reconstruction and symmetry restoration; and a Physics Layer that evaluates candidate structures through computational homogenization and expands the candidate structure set through morphological operations. As illustrated in Figure~\ref{fig:1}, these layers form a complete workflow from literature-based knowledge graph construction and the specification of design requirements to literature-linked image retrieval, image-based 3D reconstruction, structural transformations, and computational homogenization.

This framework enables users to describe structural concepts or mechanical requirements in natural language, retrieve relevant structural exemplars linked to the literature, reconstruct selected structural images into 3D candidate structures, and evaluate their effective mechanical responses. When quantitative target properties are specified, M\(^3\)Sculptor examines candidate publications in retrieval order and expands the available candidate structure set through symmetry restoration and morphological operations to identify structures with computed properties close to the targets. M\(^3\)Sculptor links user requirements and source publications to structural images, reconstructed structures, and computed mechanical properties, combining literature knowledge, image processing and structure reconstruction, and mechanical evaluation in a workflow that records the source of each candidate structure.

\FloatBarrier

\section{Methods}

\label{sec:methods}

\subsection{Knowledge extraction}

\label{sec:knowledge-extraction}

\begin{figure}[htbp]
\centering
\includegraphics[width=\linewidth,height=0.64\textheight,keepaspectratio]{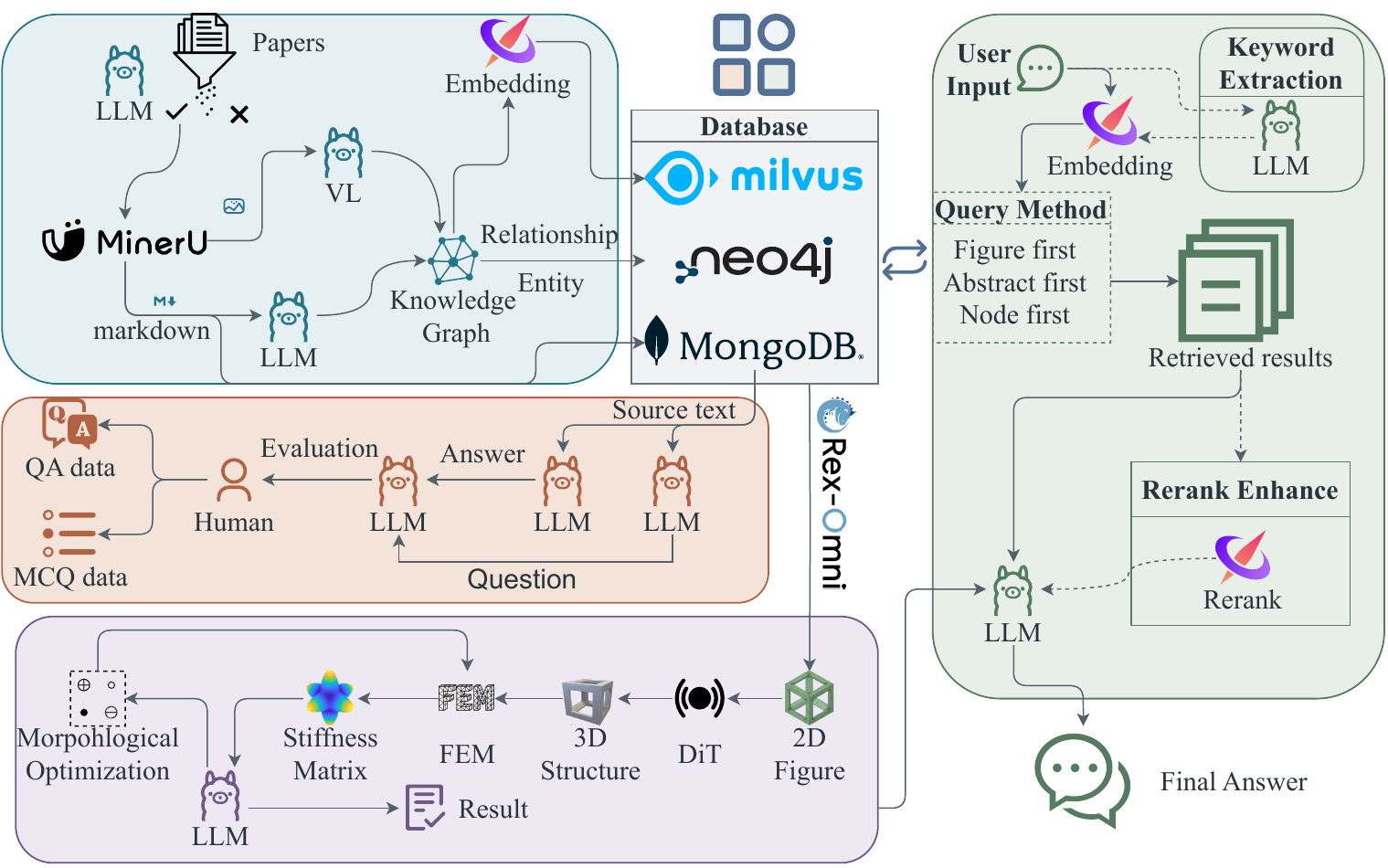}
\caption{Schematic illustration of the M\(^3\)Sculptor lifecycle. Teal section: literature preprocessing; light gray section: vector database, graph database, and unstructured text database; orange section: fine-tuning dataset construction pipeline; green section: retrieval-augmented generation (RAG) pipeline for mechanical metamaterials; purple section: M\(^3\)Sculptor agent for image-based structure reconstruction, morphological operations, and mechanical evaluation.}
\label{fig:2}
\end{figure}

We developed a standardized pipeline for extracting structured knowledge from metamaterials literature, comprising four stages: document screening and standardization, figure--text alignment, entity--relation extraction, and multimodal knowledge assembly (teal region, Figure~\ref{fig:2}).

\textbf{Document screening and standardization}

We began with candidate papers identified through keyword searches across materials science, mechanics, structural engineering, and manufacturing journals. MinerU~\citep{wangMinerUOpenSourceSolution2024} parses PDFs into unified Markdown, preserving equations (LaTeX), tables, and figures with captions---eliminating format noise and providing consistent machine-readable input. A chat model (Qwen2.5-72B-Instruct, Table~\ref{tab:1}) selects the first 5,000 tokens of each document for binary classification, determining whether papers meet mechanical metamaterial criteria (periodic architectures, mechanical behavior, structure--property relationships). The paper classification prompt is provided in Table S1 of Section S7 in the SI.

\textbf{Figure--text alignment}

Joint extraction of textual and visual information has been demonstrated for materials literature~\citep{odobeskuAgentbasedMultimodalInformation2025}. For retained papers, a vision--language model (Qwen2.5-VL-32B-Instruct, Table~\ref{tab:1}) aligns figures with referenced paragraphs and captions, enabling cross-modal retrieval. Documents are then segmented into 1,200-token chunks with an overlap of 100 tokens for subsequent extraction.

\textbf{Entity--Relation Extraction}

We designed a structured prompting mechanism inspired by GraphRAG~\citep{edgeLocalGlobalGraph2025} and LightRAG~\citep{guoLightRAGSimpleFast2024} to customize metamaterial-specific extraction. The prompt instructs the LLM to first identify all relevant entities with names, types (Structure, Material, Property, Mechanism, Method, Application), and comprehensive descriptions, then detect clearly related entity pairs, generating for each a natural-language relationship description, confidence score (0-1), and thematic keywords. This yields standardized JSON output describing relationships between entities. Considering the trade-off between LLM inference speed and output reliability, the system automatically validates schema conformance and retries up to five times for malformed outputs. The entity and relationship extraction prompt is provided in Table S2 of Section S7 in the SI.

\textbf{Multimodal knowledge assembly and storage}

Extracted entities, relations, figure-associated information, and abstract-level summaries were assembled into four types of multimodal nodes (Abstract, Figure, Entity, Formula), each assigned a unified identifier derived from the digital object identifier (DOI), file path, and node type. These nodes are stored across a tri-layer database architecture: (i) Milvus vector store~\citep{wangMilvusPurposeBuiltVector2021} containing 1,024-dimensional embeddings (Bge-m3, Table~\ref{tab:1}) for cross-modal retrieval; (ii) Neo4j graph store~\citep{Neo4j} encoding semantic relations for traversable knowledge queries; and (iii) MongoDB document store~\citep{MongoDB} preserving full Markdown and associated media for context recovery. This multimodal structure distinguishes our knowledge base from prior materials databases, which typically focus on property values---explicitly encoding not just what properties a material has, but why it has those properties through mechanism relationships, enabling reasoning about design principles.

\textbf{Incremental updates}

To support continuous literature growth, the system adopts an incremental-update mechanism: newly processed documents are subjected to the same entity--relation extraction and node-generation pipeline as the initial corpus, and the resulting nodes are integrated into the existing KG by matching on normalized entity names. Duplicate or overlapping entities and their associated relations are merged, while novel ones are appended. This approach adds new structural designs, physical mechanisms, and design methods to the knowledge base without rebuilding the full corpus index.

\begin{table}[htbp]
\centering
\caption{Models used in each system component}
\label{tab:1}
\begin{tabular}{@{}>{\raggedright\arraybackslash}p{0.30\linewidth}>{\raggedright\arraybackslash}p{0.22\linewidth}>{\raggedright\arraybackslash}p{0.40\linewidth}@{}}
\toprule
System & Model type & Model \\
\midrule
Knowledge extraction / RAG & Chat model & Qwen2.5-72B-Instruct~\citep{qwenQwen25TechnicalReport2025} \\
Knowledge extraction / RAG & Vision--language model & Qwen2.5-VL-32B-Instruct~\citep{baiQwen25VLTechnicalReport2025} \\
Knowledge extraction / RAG & Embedding model & Bge-m3~\citep{chenBGEM3EmbeddingMultiLingual2024} \\
Knowledge extraction / RAG & Rerank model & Bge-reranker-v2-m3~\citep{chenBGEM3EmbeddingMultiLingual2024} \\
Fine-tuning & Chat model & Qwen2.5-7B-Instruct~\citep{qwenQwen25TechnicalReport2025}; Qwen3.8-27B \\
\bottomrule
\end{tabular}
\end{table}

\subsection{Question--answer pair construction and LLM fine-tuning}

\label{sec:questionanswer-pair-construction-and-llm-fine-tuning}

In addition to supporting retrieval, the processed literature provides source content for constructing domain-specific training and evaluation datasets. Let the collection of papers be denoted as \(\mathcal{P}=\{p_1,p_2,\ldots,p_n\}\), where each paper \(p_n\in \mathcal{P}\) is further segmented into a set of content chunks \(p_n=\{c_1,c_2,\ldots,c_m\}\). Here, each \(c_m\) denotes a 1,200-token content chunk from \(p_n\). We developed an automated question-answer (QA) dataset construction framework based on paper content, extended to support multiple-choice question (MCQ) generation tasks. This framework comprises three core components: Question Extractor \(\mathcal{E}(c_m)\) where \(c_m\in p_n\), Answer Generator \(\mathcal{A}(q_i,c_m)\), and Verifier \(\mathcal{V}(c_m, q_i, a_i)\), where \(q_i\) indicates a question and \(a_i\) an answer. The prompts for question extraction, answer generation, and QA verification are provided in Tables S4--S6 of Section S7 in the SI; the MCQ generation and verification prompts are provided in Tables S7 and S8, respectively.

The verifier evaluates QA pairs against four criteria: (i) answers fully grounded in and explicitly supported by source chunk \(c_m\); (ii) questions unambiguously answerable from \(c_m\); (iii) answers contain no referential language and present self-contained factual statements; and (iv) both meet the level of technical detail expected in mechanical metamaterials research. Formally:

\[
\mathcal{V}(c_m, q_i, a_i) =
\begin{cases}
1, & \text{if the QA pair satisfies all validity criteria} \\
0, & \text{otherwise}
\end{cases}
\]

The question extractor and answer generator are formulated as:

\[
Q=\mathcal{E}(c_m)=\{q_1,q_2,\ldots,q_n\},
\]

\[
a_i = \mathcal{A}(q_i, c_m) \quad \text{where} \quad q_i \in Q,\ c_m \in p_n
\]

All valid QA pairs form the structured dataset:

\[
D = \mathcal{D}(p_n) = \left\{ \left(q_i, \mathcal{A}(q_i, c_m)\right) \mid q_i \in \mathcal{E}(c_m),\ c_m \in p_n,\ \mathcal{V}\left(\mathcal{A}(q_i, c_m)\right) = 1 \right\}
\]

For model training, we selected Qwen2.5-7B-Instruct and Qwen3.8-27B as the base models and fine-tuned them using low-rank adaptation (LoRA)~\citep{huLoRALowRankAdaptation2021} on a server equipped with four NVIDIA L40 GPUs, yielding M\(^3\)LLM-7B and M\(^3\)LLM-27B, respectively. Flash Attention~\citep{daoFlashAttentionFastMemoryEfficient2022} and bf16 mixed-precision training~\citep{zhengLlamaFactoryUnifiedEfficient2024} were employed to significantly improve both computational efficiency and memory utilization. Detailed training hyperparameters are provided in Table~\ref{tab:2}.

\begin{table}[htbp]
\centering
\caption{Key training parameters for M\(^3\)LLM-7B and M\(^3\)LLM-27B}
\label{tab:2}
\begin{tabular}{@{}>{\raggedright\arraybackslash}p{0.38\linewidth}>{\raggedright\arraybackslash}p{0.25\linewidth}>{\raggedright\arraybackslash}p{0.25\linewidth}@{}}
\toprule
Parameter & M\(^3\)LLM-7B & M\(^3\)LLM-27B \\
\midrule
Fine-tuning method & LoRA & LoRA \\
Learning rate & \(5\times10^{-5}\) & \(1\times10^{-4}\) \\
Batch size & 4 & 4 \\
Training epochs & 6 & 6 \\
Optimizer & AdamW & AdamW \\
Learning rate scheduler & Cosine & Cosine \\
\bottomrule
\end{tabular}
\end{table}

\subsection{Mechanical Metamaterial Sculptor}

\label{sec:mechanical-metamaterial-sculptor}

The preceding steps establish the knowledge base and domain-specific models; evaluating candidate structures against mechanical targets additionally requires structure reconstruction and mechanical computation. M\(^3\)Sculptor integrates RAG with FEA to enable fully automated construction of mechanically analyzable 3D metamaterial architectures from 2D images (purple section, Figure~\ref{fig:2}). Orchestrated via LangGraph~\citep{wangAgentAILangGraph2024} as an explicit state machine, the framework performs end-to-end structure generation and property prediction through multimodal knowledge retrieval, 3D reconstruction, structure correction, and physics-based simulation. The workflow proceeds as follows:

\begin{enumerate}
\def\labelenumi{\arabic{enumi}.}
\item
  \textbf{Knowledge Retrieval}: User queries trigger image-first RAG, converting queries to vectors and computing cosine similarity against precomputed embeddings to retrieve structural images relevant to the query.
\item
  \textbf{Parameter Extraction}: The system parses natural-language input to extract design parameters (material properties, target mechanical performance). When information is missing, a human-in-the-loop mode engages in interactive dialogue to complete the parameter set.
\item
  \textbf{Image Preprocessing}: Retrieved figures often contain annotations (dimension lines, labels, arrows) that confuse reconstruction algorithms. Rex-Omni \citep{jiangDetectAnythingNext2025} is used to extract structural regions from the background, and Qwen-Image-Edit \citep{wuQwenImageTechnicalReport2025} removes annotations while preserving structural features.
\item
  \textbf{3D Reconstruction}: The pipeline uses Hunyuan3D \citep{hunyuan3dHunyuan3D21Images2025}, a 3D generative model based on a Diffusion Transformer (DiT), to reconstruct 3D candidate structures from preprocessed images. The generated 3D structures are represented as 3D meshes. The initial meshes may contain disconnected fragments outside the largest connected component. Trimesh software~\citep{Trimesh} is employed to remove disconnected fragments and convert the largest connected mesh component into a \(64\times 64 \times 64\) voxel representation.
\item
  \textbf{Symmetry restoration}: Incomplete information about occluded regions can cause single-image 3D reconstruction to omit symmetry features of the source structure. Symmetry restoration is therefore applied to the reconstructed voxel representation to generate additional candidate structures with mirror symmetry. The voxel matrix is divided into eight substructures along the three coordinate directions. Each substructure is mirrored along the \(x\), \(y\), and \(z\) axes to construct a complete voxel matrix with mirror symmetry about all three coordinate planes. This procedure generates up to eight symmetry-restored candidate structures from the original reconstruction.
\item
  \textbf{Morphological operations}: Each voxel is face-connected to its six nearest neighbors. The central voxel is denoted by \(X_0\), and its six-neighbor stencil, including the central voxel, is defined by

  \[
  X_{ijk}=\{(i,j,k)\in\mathbb{Z}^3\mid |i|+|j|+|k|\leq1\},
  \]

  where solid and void voxels are represented by 1 and 0, respectively. Two basic operators are applied to modify the solid--void interface:

  \begin{itemize}
  \tightlist
  \item
    \textbf{Erosion:} \(X_0=\min\{X_{ijk}\}\), which converts a solid voxel into a void voxel if at least one neighboring voxel is void.
  \item
    \textbf{Dilation:} \(X_0=\max\{X_{ijk}\}\), which converts a void voxel into a solid voxel if at least one neighboring voxel is solid.
  \end{itemize}

  Repeated application of these operations generates morphologically transformed candidate structures with different relative densities and local feature sizes for subsequent evaluation against target properties. Further details of the morphological operations are provided in Section S1 of the Supplementary Information (SI).
\item
  \textbf{Mechanical property evaluation}: Computational homogenization under periodic boundary conditions yields the effective elastic stiffness matrix \(C^{H}\) of each candidate structure~\citep{dong149LineHomogenization2019}. Only candidates with positive-definite \(C^{H}\) are retained, and their compliance matrices are calculated as \(S^{H}=(C^{H})^{-1}\).

  Using the compliance matrix \(S^{H}\), we calculate Young's modulus \(E(\mathbf{d})\) along each unit loading direction \(\mathbf{d}\), together with the maximum/minimum shear modulus \(G_{\max/\min}(\mathbf{d})\) and Poisson's ratio \(\nu_{\max/\min}(\mathbf{d})\) over transverse directions perpendicular to \(\mathbf{d}\), to assess direction-dependent mechanical responses. Evaluating these quantities over all loading directions then yields the global maxima/minima of each property, denoted without direction arguments as \(E_{\max/\min}\), \(G_{\max/\min}\), and \(\nu_{\max/\min}\). The calculated properties are used for subsequent target property matching, with methodological details provided in Section S2 of the SI.
\item
  \textbf{Target property matching:} M\(^3\)Sculptor first ranks publications based on the retrieval results and recommends them one at a time in ranked order. For the current publication, candidate structures are reconstructed and their mechanical properties are calculated using the methods described above. The calculated property \(p\) of each candidate is then compared with the specified target \(p^\ast\), with a match defined by

  \[
  |p-p^\ast|\leq\delta,
  \]

  where \(\delta\) is the specified tolerance.

  If any candidate from the current publication satisfies this criterion, the one with the smallest absolute error is returned for user confirmation, and the recommendation process ends. If none satisfies the criterion, M\(^3\)Sculptor recommends the next publication in the ranked sequence and repeats structure reconstruction, mechanical evaluation, and target matching.
\end{enumerate}

\FloatBarrier

\section{Results}

\label{sec:results}

\subsection{Multimodal Knowledge Graph}

\label{sec:multimodal-knowledge-graph}

Using domain-specific search keywords listed in Section S4.1 of the SI, members of our research group manually downloaded 6,000 publications on metamaterials across materials science, engineering mechanics, structural design, manufacturing science, and physics. To identify studies focused on mechanical metamaterials, we developed an automated literature classification workflow based on LLMs. The system evaluates the content of retrieved articles to determine their relevance to mechanical metamaterials and select publications for subsequent processing. Semantic prescreening is performed through document content analysis beyond keyword matching, followed by multiple rounds of independent review to ensure classification accuracy. This process identified 3,272 highly relevant publications, forming the core corpus for knowledge extraction and model training. The resulting KG contains approximately 440,000 nodes and 1.7 million semantic relationships, encompassing 3,272 abstracts, 34,281 images with captions, and 48,221 formulas. These data support literature retrieval and structural discovery across publications.

\begin{figure}[htbp]
\centering
\includegraphics[width=\linewidth,height=0.64\textheight,keepaspectratio,trim={0 24bp 0 30bp},clip]{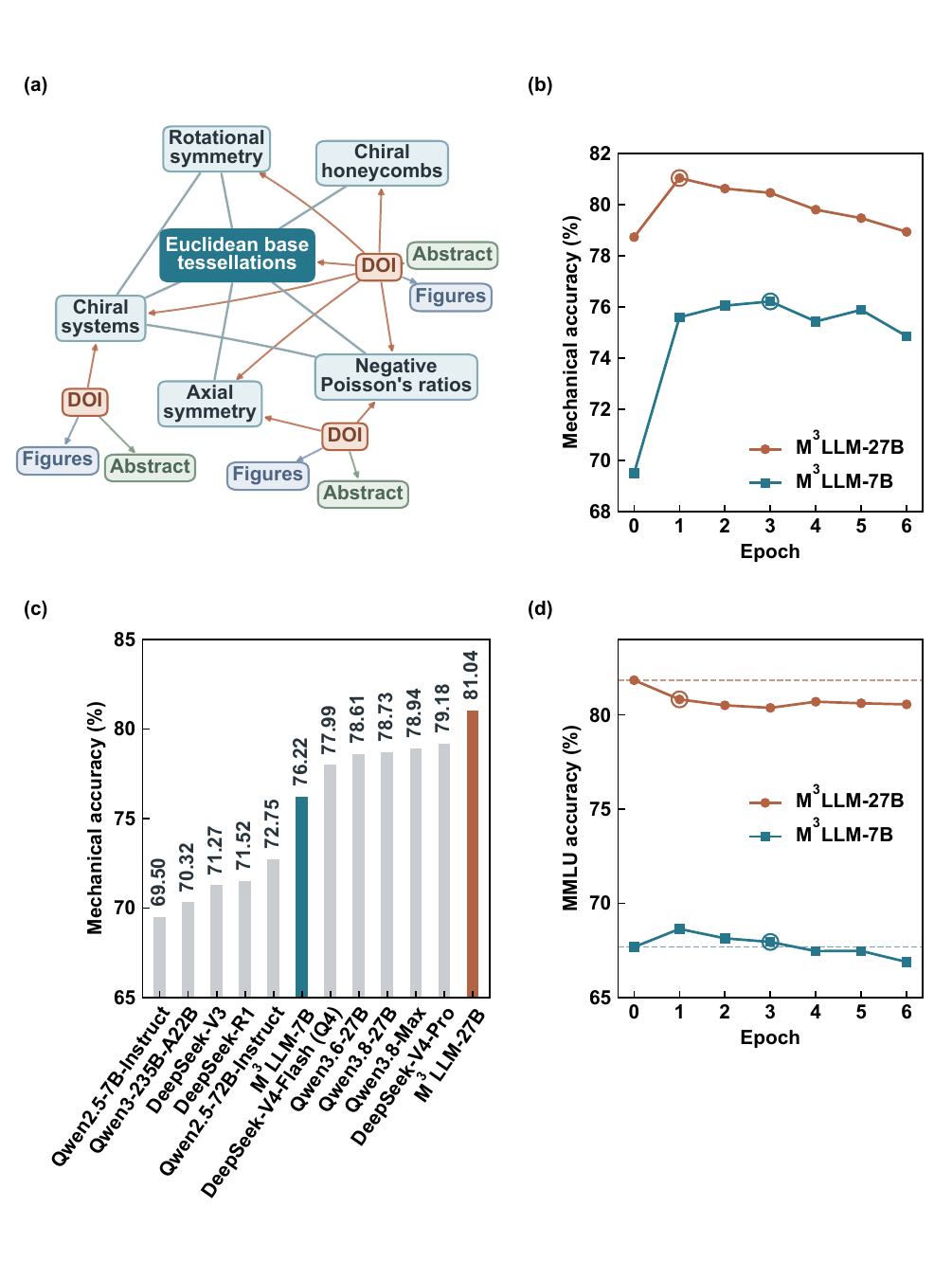}
\caption{Multimodal knowledge organization and model evaluation on domain-specific and general-domain benchmarks. (a) A local KG centered on ``Euclidean base tessellations,'' with DOI nodes linking structural and property concepts to abstracts and figures. (b) Accuracy of M\(^3\)LLM-7B and M\(^3\)LLM-27B on mechanical metamaterial MCQs before fine-tuning (epoch 0) and over six training epochs. Open circles indicate the best-performing epoch for each model. (c) Accuracy of different models on the same domain-specific test set. (d) MMLU accuracy over epochs 0--6. Epoch 0 denotes the baseline before domain-specific fine-tuning; dashed lines indicate baseline accuracies. Open circles mark the final models selected by domain-specific MCQ accuracy (7B: epoch 3; 27B: epoch 1).}
\label{fig:3}
\end{figure}

The knowledge base organizes information scattered across publications into retrievable design insights through relationships between entities. For example, the ``Euclidean base tessellations'' entity in Figure~\ref{fig:3}a is linked to rotational symmetry, axial symmetry, chiral systems, and chiral honeycombs, with further connections to negative Poisson's ratio. DOI nodes connect these concepts to abstracts and figures from the source publications, allowing retrieval to follow structure--mechanism--property relationships while preserving traceability to specific publications and their visual evidence. These connections provide context for the model to organize domain knowledge and answer questions about structures and properties.

\subsection{Domain-specific model fine-tuning}

\label{sec:domain-specific-model-fine-tuning}

Using the publication collection described above, we constructed QA and MCQ datasets for domain-specific fine-tuning and evaluation on a held-out test set. The Question Extractor, Answer Generator, and Verifier perform question generation, answer formulation, and quality screening, respectively. Following quality screening, the final dataset comprised 71,400 QA pairs and 24,730 MCQs. The data were split by DOI at a 9:1 ratio to prevent the same publication from appearing in both the training and test sets. The training set contains 2,944 DOIs, 64,376 QA pairs, and 22,304 MCQs, while the test set contains 328 DOIs, 7,024 QA pairs, and 2,426 MCQs.

Using this DOI-based split, we first examined domain-specific performance during training. Figure~\ref{fig:3}b presents the accuracy of M\(^3\)LLM-7B and M\(^3\)LLM-27B on mechanical metamaterial MCQs before fine-tuning (epoch 0) and over six training epochs. The 7B model improved from 69.50\% before fine-tuning to 75.60\% at epoch 1 and 76.22\% at epoch 3, then fluctuated and declined to 74.86\% at epoch 6. The 27B model improved from 78.73\% before fine-tuning to its highest accuracy of 81.04\% at epoch 1, followed by a gradual decline to 78.94\% at epoch 6. The two models therefore reached their best performance at different epochs, and additional training did not produce sustained gains.

Figure~\ref{fig:3}c further compares the fine-tuned models with their respective base models and other general-purpose models to assess the benefits of domain adaptation. M\(^3\)LLM-7B achieved an accuracy of 76.22\%, exceeding the 69.50\% accuracy of its base model, Qwen2.5-7B-Instruct, by 6.72 percentage points. It also outperformed contemporary models, including Qwen2.5-72B-Instruct, DeepSeek-V3, and DeepSeek-R1, demonstrating that domain-specific fine-tuning can enable a smaller model to outperform larger models of the same generation on mechanical metamaterial knowledge tasks. More recent general-purpose models, DeepSeek-V4-Flash~\citep{deepseek-aiDeepSeekV4TechnicalReport2026}, Qwen3.6-27B, and Qwen3.8-27B, achieved accuracies of 77.99\%, 78.61\%, and 78.73\%, respectively, surpassing M\(^3\)LLM-7B. We also evaluated two trillion-parameter general-purpose models on the same test set: Qwen3.8-Max, with 2.4 trillion (2.4T) parameters, achieved an accuracy of 78.94\%, while DeepSeek-V4-Pro~\citep{deepseek-aiDeepSeekV4TechnicalReport2026}, with 1.6 trillion (1.6T) parameters, achieved 79.18\%. Domain-specific fine-tuning of Qwen3.8-27B further increased accuracy to 81.04\% for M\(^3\)LLM-27B, a gain of 2.31 percentage points over its base model and the highest accuracy among the models compared. These results show that domain-specific fine-tuning improves mechanical metamaterial MCQ accuracy for both model sizes.

To examine whether these domain-specific gains were accompanied by changes in general benchmark performance, we evaluated both models on the Massive Multitask Language Understanding (MMLU) benchmark~\citep{hendrycksMeasuringMassiveMultitask2021} before fine-tuning (epoch 0) and after each of the six training epochs (Figure~\ref{fig:3}d). For M\(^3\)LLM-7B, MMLU accuracy initially increased and then declined, reaching 67.95\% at epoch 3, when domain-specific MCQ accuracy peaked at 76.22\%. Compared with the 7B base model, this checkpoint improved domain-specific accuracy by 6.72 percentage points while retaining an MMLU accuracy slightly above the baseline of 67.68\%. For M\(^3\)LLM-27B, domain-specific accuracy peaked at 81.04\% after just one epoch, a gain of 2.31 percentage points over its base model, while MMLU accuracy decreased from 81.84\% to 80.82\%, a loss of 1.02 percentage points. With further training, the 7B model's MMLU accuracy fell below its baseline, reaching 66.89\% at epoch 6, whereas the 27B model remained below its baseline with small fluctuations, ending at 80.56\%. As shown in Figure~\ref{fig:3}b, the two models reached their highest domain-specific MCQ accuracies at different epochs, and subsequent training did not surpass these peaks. We therefore used the highest domain-specific MCQ accuracy as the model selection criterion, selecting epoch 3 for M\(^3\)LLM-7B (76.22\%) and epoch 1 for M\(^3\)LLM-27B (81.04\%). The domain-specific MCQ results and the MMLU results in Figure~\ref{fig:3}d together characterize the gains in specialized knowledge and the accompanying changes in general benchmark performance at the selected checkpoints. For applications focused on mechanical metamaterial knowledge, M\(^3\)LLM-27B combines its performance on the domain-specific test set with the ability to run inference locally on two NVIDIA RTX A6000 GPUs. This combination provides a practical option for researchers with limited hardware resources, even though larger general-purpose models such as DeepSeek-V4-Pro retain advantages across a broader range of tasks.

Following the benchmark evaluations, we examined example responses to illustrate how M\(^3\)LLM-7B uses KG evidence to connect structures with mechanisms in the question-answering workflow. For the question ``How do negative-stiffness metamaterials achieve vibration isolation?'', Qwen3-235B-A22B~\citep{yangQwen3TechnicalReport2025} and DeepSeek-V3 primarily discuss general concepts such as bistable units, geometric nonlinearity, snap-through instability, and manufacturing precision. In contrast, M\(^3\)LLM-7B, supported by KG evidence, provides more specific explanations by connecting quasi-zero-stiffness designs that combine positive and negative stiffness, the regulation of cavity pressure and hysteretic damping through openings in disk-shaped structures, and vibration isolation experiments involving multidimensional negative-stiffness configurations. The complete responses are provided in Section S9 of the SI. Such mechanistic explanations rely on traceable literature evidence. For questions involving figures, tables, or information from multiple publications, image-first, abstract-first, and node-first retrieval jointly provide context. Incremental KG updates allow newly added publications to be retrieved without further model fine-tuning. Structural images associated with the responses also serve as inputs for subsequent structure reconstruction, extending knowledge-based question answering to the mechanical analysis of specific configurations.

\subsection{Reconstruction of structures from literature}

\label{sec:reconstruction-of-structures-from-literature}

\begin{figure}[htbp]
\centering
\includegraphics[width=\linewidth,height=0.64\textheight,keepaspectratio]{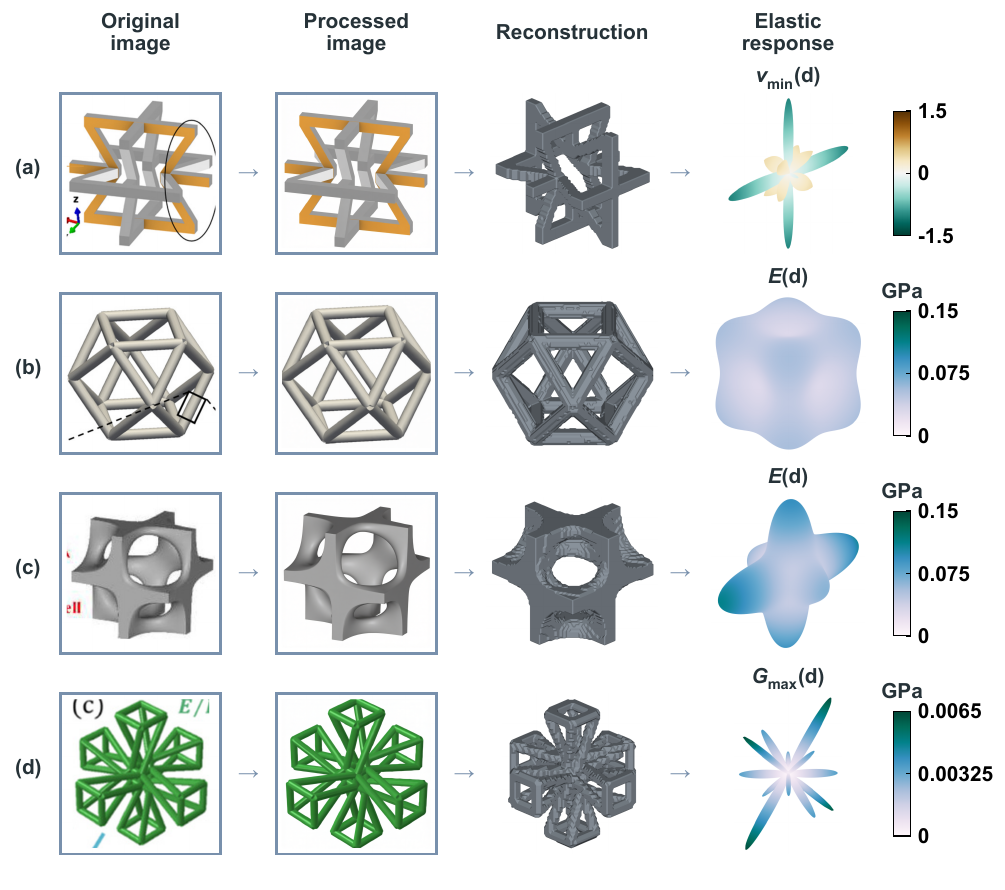}
\caption{Preprocessing, 3D reconstruction, and direction-dependent elastic responses of structural images from literature. Each row shows the original image, processed image, reconstructed structure, and elastic response surface. (a) Zigzag-beam framework and the directional minimum Poisson's ratio \(\nu_{\min}(\mathbf{d})\); original image taken from Teng et al. \citep{tengSimple3DReentrant2022}. (b) Cuboctahedral lattice and Young's modulus \(E\); original image taken from Jackson et al. \citep{jacksonFieldResponsiveMechanical2018}. (c) Perforated curved-surface structure and Young's modulus \(E\); original image taken from Xiao et al. \citep{xiaoLargeDeformationResponse2024}. (d) Branched strut structure and the directional maximum shear modulus \(G_{\max}(\mathbf{d})\); original image taken from Xu et al. \citep{xu3DChiralMetamaterial2022}. Image processing, 3D reconstruction, and elastic-response calculations were performed in this work. Constituent material parameters are \(E_s=1\) GPa and \(\nu_s=0.3\). Moduli are expressed in GPa, and Poisson's ratio is dimensionless. Surfaces are scaled to fit their respective display regions; numerical values should be read from the color bars. For negative Poisson's ratio surfaces, radial distances represent absolute values, while colors retain the sign.}
\label{fig:4}
\end{figure}

To obtain candidate structures for mechanical analysis, M\(^3\)Sculptor preprocesses structural images retrieved from relevant publications, reconstructs the structures in three dimensions, and evaluates their mechanical properties. Figure~\ref{fig:4} presents four examples, with each row showing the original image, processed image, reconstructed structure, and direction-dependent elastic response from left to right. These literature images contain arrows, coordinate labels, dimension lines, text, and shading in addition to structural outlines. Nonstructural elements that interfere with reconstruction must therefore be removed before recovering the main structural features. All four examples use the same constituent material parameters, \(E_s=1\) GPa and \(\nu_s=0.3\), to compare the mechanical responses of the reconstructed configurations under consistent computational conditions.

Annotations and variations in image quality present different challenges for structure reconstruction. The original image of the zigzag-beam framework in Figure~\ref{fig:4}a, taken from Teng et al. \citep{tengSimple3DReentrant2022}, contains directional arrows and coordinate labels. Preprocessing preserves the main structure of the staggered beams, and the reconstructed structure exhibits negative Poisson's ratios in certain directions, with a minimum value of approximately \ensuremath{-}1.04 on the plotted \(\nu_{\min}(\mathbf{d})\) surface. The original image of the cuboctahedral lattice in Figure~\ref{fig:4}b was taken from Jackson et al. \citep{jacksonFieldResponsiveMechanical2018}. Removing dimension annotations enables reconstruction of a polyhedral strut framework with a direction-dependent Young's modulus of approximately 0.03--0.06 GPa. The original image of the perforated curved-surface structure in Figure~\ref{fig:4}c, taken from Xiao et al. \citep{xiaoLargeDeformationResponse2024}, is visually unclear and contains text annotations. Processing produces distinguishable openings and surface boundaries, and the reconstructed structure has a direction-dependent Young's modulus of approximately 0.04--0.11 GPa, indicating greater directional variation than the structure in Figure~\ref{fig:4}b. The original image of the branched strut structure in Figure~\ref{fig:4}d was taken from Xu et al. \citep{xu3DChiralMetamaterial2022}. After text removal and reconstruction, the structure retains its main branches extending outward from the center. The maximum shear modulus over all directions is approximately 0.01 GPa.

These examples show how the workflow reconstructs struts, openings, and curved surfaces from literature images to produce structures suitable for computation. The calculated responses link literature-derived configurations to mechanical properties, enabling subsequent comparison and selection of candidate structures against specified targets.

\subsection{\texorpdfstring{Structural design with M\(^3\)Sculptor}{Structural design with M³Sculptor}}

\label{sec:structural-design-with-m3sculptor}

Following mechanical characterization of the reconstructed structures, we examine whether these literature-derived configurations can satisfy specified design targets. When a quantitative target property is provided alongside a natural-language topic, the system evaluates publications sequentially in the order recommended by RAG and compares the computed properties of their candidate structures with the target. For each publication, if mechanically stable candidate structures satisfy the tolerance criterion, the candidate structure with the smallest absolute error is returned; otherwise, the system proceeds to the next publication.

To evaluate this sequential recommendation and property-matching workflow, we constructed an evaluation set of 30 natural-language queries: nine short queries focused on structural features, seven short queries focused on mechanical characteristics, and 14 longer queries combining structural features with mechanical property topics. The target set comprises 26 Poisson's ratio targets, nine Young's modulus targets, and seven shear modulus targets, yielding 1,260 query--target combinations. All three properties are evaluated using the absolute error criterion defined in Methods. The main evaluation uses \(\delta=0.01\), with dimensionless tolerance for Poisson's ratio and tolerance in GPa for Young's and shear moduli. Tolerance sensitivity is assessed by increasing the tolerance from 0.01 to 0.05 in increments of 0.005. The complete query and target sets are provided in Sections S5.1--S5.3 of the SI.

\begin{figure}[htbp]
\centering
\includegraphics[width=\linewidth,height=0.64\textheight,keepaspectratio]{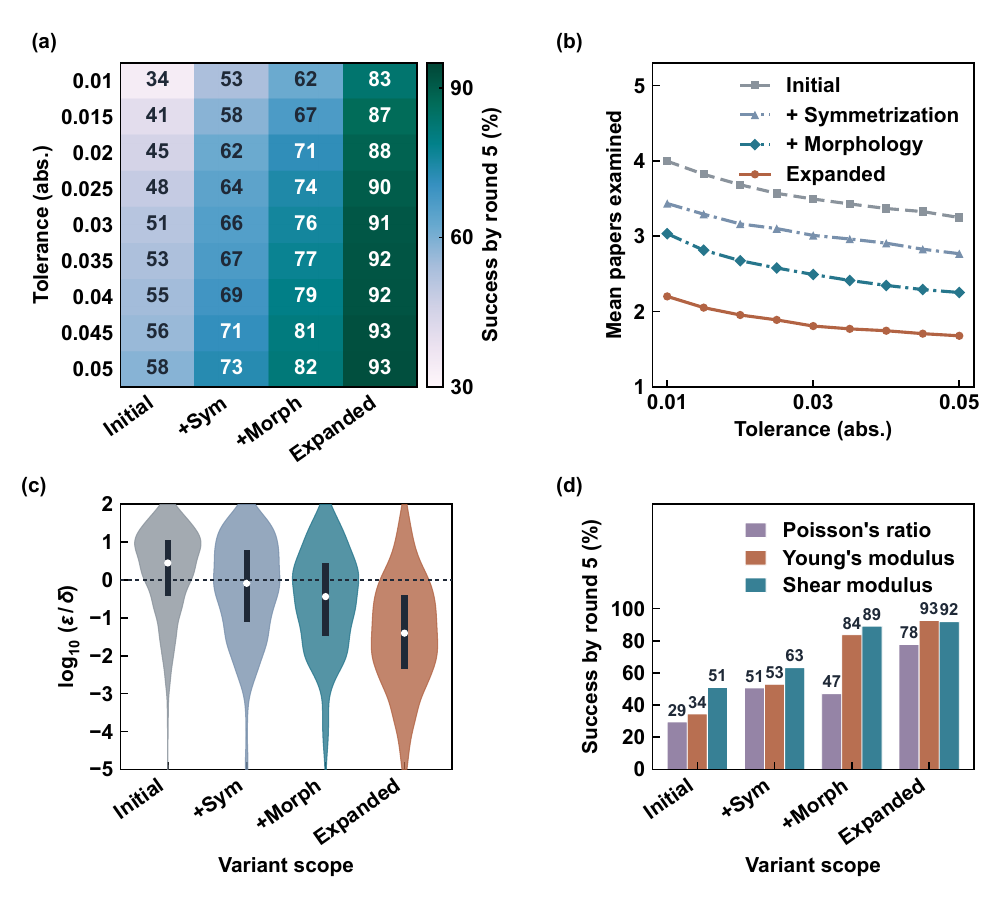}
\caption{Effects of tolerance and candidate structure sets on target-matching structure discovery over multiple rounds. All four settings share the same recommendation sequences of topically relevant publications and the same property targets: initial reconstructed structures (Initial), symmetry-restored structures (+Sym), morphologically transformed structures (+Morph), and all stable candidate structures (Expanded). (a) Cumulative success rates within five rounds at different absolute tolerances. (b) Mean number of publications examined before retrieval terminates, with unsuccessful combinations assigned a value of 5. (c) Distribution of the minimum normalized error over five rounds at \(\delta=0.01\). The dashed line indicates \(\varepsilon=\delta\); white dots and thick dark lines represent medians and interquartile ranges, respectively. (d) Cumulative success rates within five rounds for Poisson's ratio, Young's modulus, and shear modulus at \(\delta=0.01\). Tolerances are dimensionless for Poisson's ratio and expressed in GPa for moduli.}
\label{fig:5}
\end{figure}

Under these query, target, and tolerance settings, we compared different candidate structure sets to assess the contributions of initially reconstructed structures and subsequent structural transformations to target matching. Figure~\ref{fig:5} compares four settings: initially reconstructed structures alone (Initial), structures obtained through symmetry restoration (+Sym), structures obtained through morphological transformations (+Morph), and an expanded set containing the initial structures and all stable structures generated using both types of operations (Expanded). All four settings use the same recommendation sequences of topically relevant publications, allowing the contribution of expansion of the candidate structure set to target matching to be assessed.

The differences among these settings are first reflected in the proportion of query--target combinations successfully matched within five rounds. As shown in Figure~\ref{fig:5}a, at the strict tolerance of \(\delta=0.01\), the cumulative success rate within five rounds is 34.13\% for Initial, 53.25\% for +Sym, 61.98\% for +Morph, and 83.25\% for Expanded. Success rates increase as the tolerance is relaxed, consistently following the order Initial \textless{} +Sym \textless{} +Morph \textless{} Expanded. Even at a tolerance of 0.05, Initial achieves a success rate of only 58.41\%, below that of Expanded at 0.01. Expansion of the candidate structure set therefore increases the coverage of feasible structures under stricter property requirements.

Although cumulative success rates indicate target coverage, they do not describe how many publications must be examined before a feasible candidate structure is found. Figure~\ref{fig:5}b therefore compares the mean number of publications examined before retrieval terminates. For successful combinations, this is the number examined up to the first match; combinations with no match within five rounds are assigned a value of 5. At \(\delta=0.01\), the mean decreases from 4.00 for Initial to 2.20 for Expanded, a reduction of approximately 45\%, while +Sym and +Morph require 3.43 and 3.03 publications, respectively. Expanding the candidate structure set thus increases the proportion of successful matches within five rounds and enables target-matching candidate structures to be found earlier in the fixed recommendation sequence.

Success rates and publication counts depend on whether the tolerance criterion is met. To further assess how closely the properties of candidate structures approach the targets, Figure~\ref{fig:5}c examines the continuous error distribution. Let \(\varepsilon\) denote the minimum absolute error among all candidate structures from the first five rounds. The normalized error is plotted as \(\log_{10}(\varepsilon/\delta)\), with zero corresponding to the tolerance boundary. At \(\delta=0.01\), the median values of \(\varepsilon/\delta\) are 2.79, 0.81, 0.36, and 0.04 for Initial, +Sym, +Morph, and Expanded, respectively, corresponding to a reduction of approximately 98.6\% from Initial to Expanded. This indicates an overall shift toward closer target matching, extending beyond changes in a small subset of samples near the tolerance boundary.

The overall error reduction demonstrates improved target matching, but individual properties may respond differently to structural transformations. Figure~\ref{fig:5}d therefore separates the cumulative success rates within five rounds by property type. For Young's and shear moduli, success rates increase from 34.44\% and 50.95\% for Initial to 83.70\% and 89.05\% for +Morph, respectively, approaching the Expanded results of 92.59\% and 91.90\%. Morphological operations provide a means of tuning elastic moduli by changing member thickness and solid volume fraction, potentially also modifying local connectivity and load paths. This explains the substantial increases in target-matching success rates for Young's and shear moduli under +Morph. Poisson's ratio is closely related to internal deformation modes and the coupling between transverse and axial deformation, both of which may be affected by either type of operation. Including structures obtained through both types of transformations broadens the coverage of Poisson's ratio targets.

\subsection{Case studies of target property matching}

\label{sec:case-studies-of-target-property-matching}

\begin{figure}[htbp]
\centering
\includegraphics[width=\linewidth,height=0.64\textheight,keepaspectratio]{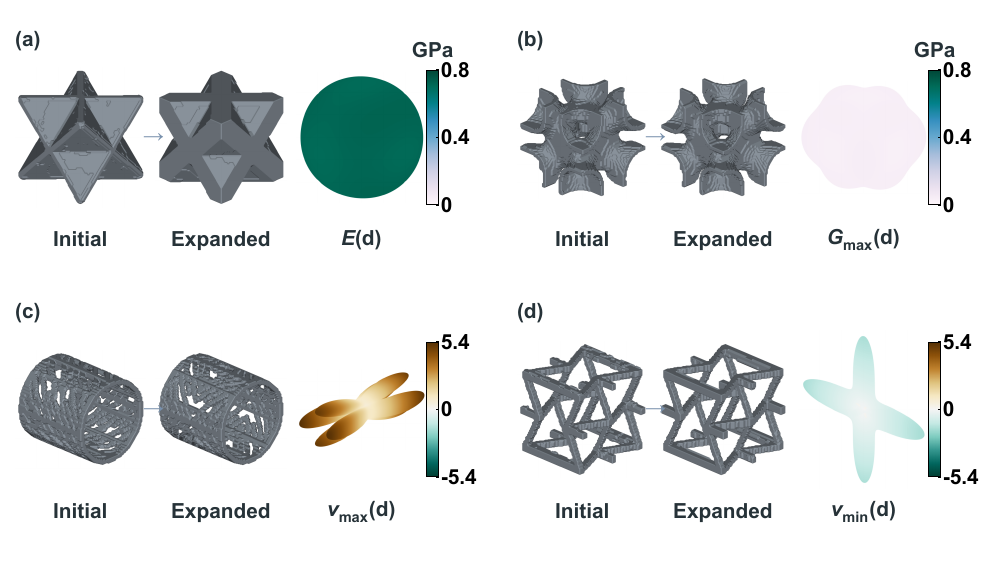}
\caption{Design examples combining structural features with target properties. Each panel shows the initial structure (Initial), candidate structure selected from the expanded set (Expanded), and the selected structure's direction-dependent elastic response from left to right. (a) Closed-cell structure, \(E_z\): 0.36 \ensuremath{\rightarrow} 0.70 GPa. (b) Triply periodic minimal surface structure, \(G_{\max}\): 0.04 \ensuremath{\rightarrow} 0.05 GPa. (c) Periodic structure with tunable Poisson's ratio, \(\nu_{zy}\): 0.84 \ensuremath{\rightarrow} 1.00. (d) Negative Poisson's ratio structure, \(\nu_{xz}\): \ensuremath{-}1.44 \ensuremath{\rightarrow} \ensuremath{-}1.50. The directional responses shown are \(E(\mathbf{d})\), \(G_{\max}(\mathbf{d})\), \(\nu_{\max}(\mathbf{d})\), and \(\nu_{\min}(\mathbf{d})\), respectively. Poisson's ratio is dimensionless, and its subscripts follow the convention \(\nu_{ij}=-S_{ij}/S_{jj}\), where the second subscript denotes the loading direction.}
\label{fig:6}
\end{figure}

The statistical results above reveal how the two types of structural transformations contribute to different property targets. Figure~\ref{fig:6} further illustrates their effects on structure and mechanical response through four design examples: a closed-cell structure, a triply periodic minimal surface structure, a periodic structure with tunable Poisson's ratio, and a negative Poisson's ratio structure. Each case combines a natural-language description of structural requirements with a specified target property. The mechanical responses of the initial reconstructed structure and the candidate structure selected from the expanded set are compared to assess how structural transformations contribute to meeting the target. An absolute tolerance of 0.01 is used throughout, expressed in GPa for moduli and dimensionless for Poisson's ratio.

We first consider Young's and shear modulus targets. For the query ``closed-cell structures with isotropic elastic properties approaching the theoretical upper bound,'' a Young's modulus target of 0.70 GPa is specified. The system identifies a suitable candidate structure in the first recommendation round (Figure~\ref{fig:6}a). Symmetry restoration and dilation increase \(E_z\) from 0.36 GPa to 0.70 GPa, with directional Young's moduli ranging from 0.70 to 0.72 GPa. The nearly spherical response surface indicates limited directional variation. For the query ``triply periodic minimal surface structures,'' a shear modulus target of 0.05 GPa is specified, and a suitable candidate structure is also identified in the first round (Figure~\ref{fig:6}b). Symmetry restoration increases the structure's maximum shear modulus \(G_{\max}\) from 0.04 GPa to 0.05 GPa.

We further examine positive and negative Poisson's ratio targets to demonstrate control of the transverse deformation response. For the query ``2D periodic structures with Poisson's ratio controlled by geometric parameters,'' the target Poisson's ratio is set to 1.00. The system identifies the candidate structure shown in Figure~\ref{fig:6}c in the second recommendation round, with symmetry restoration increasing \(\nu_{zy}\) of the reconstructed 3D structure from 0.84 to 1.00. For the query ``Negative Poisson's ratio structures,'' the target is set to \ensuremath{-}1.50. Symmetry restoration decreases \(\nu_{xz}\) of the structure in Figure~\ref{fig:6}d from \ensuremath{-}1.44 to \ensuremath{-}1.50, satisfying the target requirement. In both cases, Poisson's ratio is adjusted through symmetry restoration. Together with the modulus examples, these cases demonstrate how literature-derived configurations and their structural transformations can be used to meet different mechanical targets.

\FloatBarrier

\section{Conclusion}

\label{sec:conclusion}

We present M\(^3\)Sculptor, a multi-agent framework for the automated design of mechanical metamaterials that integrates natural-language understanding, literature knowledge retrieval, 3D structure reconstruction, and mechanical computation into a traceable automated design workflow. The framework uses structural knowledge from existing literature to guide the generation of candidate configurations, modifies these structures through symmetry restoration and morphological transformations, and verifies their mechanical responses through computational homogenization. At an absolute tolerance of 0.01, these transformations increase the success rate for discovering structures that meet target properties over five rounds from 34.13\% to 83.25\%. This work provides a practical route for translating design experience documented in the literature into structural designs that can be computationally evaluated and verified, enabling automated metamaterial design to draw on both domain knowledge and mechanical computation when exploring structures for target performance.

\FloatBarrier

\section*{Declaration of competing interest}

\label{sec:declaration-of-competing-interest}

The authors declare that they have no known competing financial interests or personal relationships that could have appeared to influence the work reported in this paper.

\FloatBarrier

\section*{Data availability declaration}

\label{sec:data-availability-declaration}

The source code and data associated with this study will be made publicly available on GitHub upon acceptance for publication.

\FloatBarrier

\section*{Acknowledgments}

\label{sec:acknowledgments}

This work was supported by the Advanced Materials-National Major Science and Technology Project (Grant No.~2025ZD0620100) and the National Natural Science Foundation of China (Grant Nos. 12572125 and 12421002). Y.L. acknowledges support from the Research Grants Council of the Hong Kong Special Administrative Region, China, through the Collaborative Research Fund (CRF; Project No.~C7074-23G). The authors thank Jiaxuan Ma, Mengqiu Zhu, Dongxu Zuo, Shijie Zhang, Yiyuan Chen, Ziyi Ye, Minjie Gui, Jianke Du, Jiakun Wang, and Xu Geng for their assistance with collecting the research articles.

\FloatBarrier

\clearpage


\section*{Supplementary material}

# S1. Morphological operations

As depicted in Figure S1, morphological operations regulate global geometry via a sliding structuring element traversed across the image grid (64 × 64 resolution). The structuring element comprises a central pixel and its four orthogonal neighbors, constituting a 4-connected neighborhood in 2D space (analogous to a 6-connected neighborhood in 3D). Based on this configuration, erosion and dilation operators are defined. Erosion is executed by computing the minimum value within the neighborhood; specifically, the central pixel is assigned a void state (0) if any element within the structuring element is void, thereby effectively suppressing isolated or morphologically thin features. Conversely, dilation employs the maximum value within the neighborhood, assigning a solid state (1) to the central pixel provided at least one solid pixel exists within the neighborhood. This mechanism serves to restore local connectivity and bridge narrow discontinuities. The localized view in the figure exemplifies this duality, wherein a representative pixel is classified as solid (1) during dilation and void (0) during erosion.

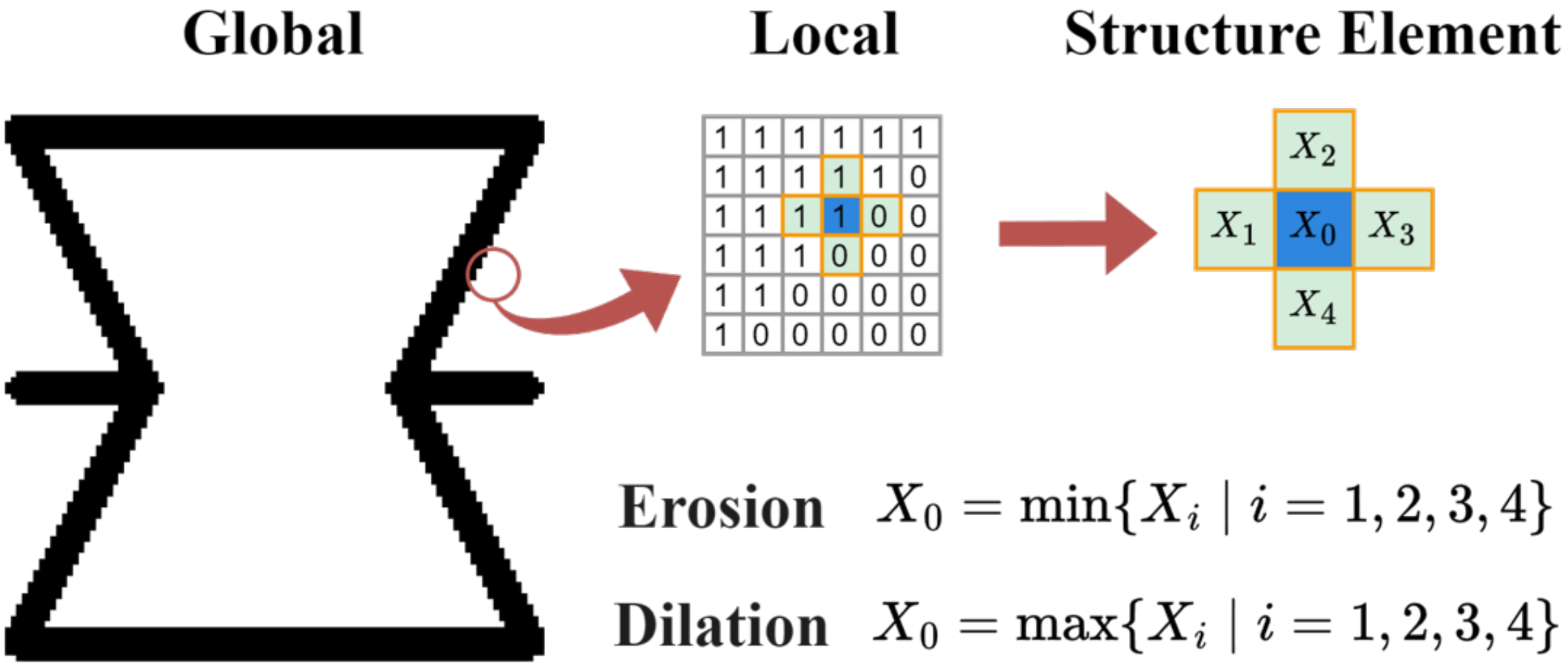


***Figure S1.*** *The process utilizes a 4-connected structuring element consisting of a central pixel and four orthogonal neighbors. Erosion is defined by the local minimum to remove isolated features, while dilation is defined by the local maximum to restore connectivity.*

# S2. Computational homogenization and directional elastic properties

## S2.1. Homogenized stiffness tensor

The homogenized constitutive matrix $C^H$ is calculated from the element displacements and the global displacement field. Its entries are obtained as follows [1]:

$$C_{ijkl}^{H} = \frac{1}{|\Omega|} \int_{\Omega} \left( \varepsilon_{pq}^{0(ij)} - \varepsilon_{pq}^{(ij)} \right) C_{pqrs} \left( \varepsilon_{rs}^{0(ij)} - \varepsilon_{rs}^{(ij)} \right) d\Omega,$$

where $\Omega$ denotes the unit-cell domain and $|\Omega|$ its volume; $C_{pqrs}$ is the local elasticity tensor; $\varepsilon_{pq}^{0(ij)}$ denotes the prescribed macroscopic strain field; locally varying strain fields $\varepsilon_{pq}^{(ij)}$ are defined as

$$\varepsilon_{pq}^{(ij)} = \varepsilon_{pq}\left(\chi_{ij}\right) = \frac{1}{2}\left( \chi_{p,q}^{ij} + \chi_{q,p}^{ij} \right)$$

where $\chi_{q,p}^{ij} = \dfrac{\partial u_q}{\partial x_p}, \chi_{p,q}^{ij} = \dfrac{\partial u_p}{\partial x_q}$

with $u_p$ and $u_q$ being displacement fields. $\chi^{kl}$ can be found by solving the following equation:

$$\int_{\Omega} C_{ijpq} \varepsilon_{ij}(v) \varepsilon_{pq}\left(\chi^{kl}\right) d\Omega = \int_{\Omega} C_{ijpq} \varepsilon_{ij}(v) \varepsilon_{pq}^{0(kl)} d\Omega \, \forall \, v$$

Here, $v$ is a virtual displacement field. The open-source MATLAB code used to compute the $C_{ijkl}^{H}$ was refactored into Python code to facilitate its use in the present work, although this resulted in a decrease in computational efficiency.

## S2.2. Direction-dependent engineering constants

The compliance matrix is then obtained as $S^H = \left(C^H\right)^{-1}$. From the compliance matrix, the system computes the effective Young’s modulus, Poisson’s ratio, and shear modulus along arbitrary directions [2]. For a loading direction defined by the unit vector $d = (\sin\theta\cos\phi, \sin\theta\sin\phi, \cos\theta)$ in spherical coordinates, the directional stiffness is obtained through contraction of the compliance tensor:

$$E(d) = \left( \sum_{i,j,k,l=x,y,z} d_i d_j d_k d_l S_{ijkl}^{H} \right)^{-1}$$

To evaluate transverse deformation for Poisson’s ratio, the system constructs all admissible orthogonal directions $t(\chi)$ by rotating around $d$ with an angle $\chi \in [-\pi, \pi]$, such that $d \bullet t(\chi) = 0$:

$$t(\chi) = \begin{pmatrix} \cos\theta\cos\phi\cos\chi - \sin\phi\sin\chi \\ \cos\theta\sin\phi\cos\chi + \cos\phi\sin\chi \\ -\sin\theta\cos\chi \end{pmatrix}$$

For each direction, the corresponding transverse strain is computed as

$$\varepsilon_T(\chi) = t_i(\chi) t_j(\chi) S_{ijkl}^{H} d_k d_l,$$

which yields the directional Poisson’s ratio

$$\nu(\theta,\phi,\chi)=-\frac{\varepsilon_T(\chi)}{\varepsilon_L}.$$

For anisotropic shear modulus, the 6×6 compliance matrix $S$ in Voigt notation is used. The shear direction $t$ is obtained by rotating around $d$ by angle $\chi$:

$$t(\chi)=\begin{pmatrix}\cos\theta\cos\phi\cos\chi-\sin\phi\sin\chi\\ \cos\theta\sin\phi\cos\chi+\cos\phi\sin\chi\\ -\sin\theta\cos\chi\end{pmatrix}$$

The shear modulus is calculated as:

$$G(\theta,\phi,\chi)=\left(4\sum_{i,j=1}^{6}S_{ij}\varepsilon_i\varepsilon_j\right)^{-1}$$

where the strain components are:

$$\begin{gathered}\varepsilon_1=d_xt_x,\varepsilon_2=d_yt_y,\varepsilon_3=d_zt_z,\\ \varepsilon_4=1/2(d_yt_z+d_zt_y),\varepsilon_5=1/2(d_xt_z+d_zt_x),\varepsilon_6=1/2(d_xt_y+d_yt_x)\end{gathered}$$

## S2.3. Directional and global extrema

Let $d=(\sin\theta\cos\phi,\sin\theta\sin\phi,\cos\theta)$ denote the unit loading direction, with $\theta\in[0,\pi]$ and $\phi\in$ ¿. The polar angle $\theta$ is measured from the positive $z$-axis, and the azimuthal angle $\phi$ is measured in the $xy$-plane from the positive $x$-axis toward the positive $y$-axis. For each fixed $d$, the unit transverse vector $t$ varies in the perpendicular plane, parameterized by the rotation angle $\chi$. All angles are expressed in radians. The Poisson’s ratio $\nu(d,t)$ describes transverse strain along $t$ under uniaxial loading along $d$, and $G(d,t)$ is the shear modulus associated with this orthogonal pair.

The directional Young’s modulus $E(d)$ depends only on the loading direction and requires no transverse optimization. The axial moduli $E_x$, $E_y$, and $E_z$ correspond to loading along the $x$, $y$, and $z$ axes, respectively.

The directional extrema are defined as follows:

$$\nu_{max}(d)=\underset{\|t\|=1,d\cdot t=0}{max}\nu(d,t),\nu_{min}(d)=\underset{\|t\|=1,d\cdot t=0}{min}\nu(d,t).$$

$$G_{max}(d)=\underset{\|t\|=1,d\cdot t=0}{max}G(d,t),G_{min}(d)=\underset{\|t\|=1,d\cdot t=0}{min}G(d,t).$$

For the directional surfaces, these transverse extrema are evaluated using symmetric $2\times2$ matrices in an orthonormal basis of the plane perpendicular to $d$. The smallest and largest eigenvalues of the Poisson’s-ratio quadratic form give $\nu_{min}(d)$ and $\nu_{max}(d)$, respectively. For the inverse-shear-modulus quadratic form, with eigenvalues $0<\lambda_1\leq\lambda_2$, the extrema are $G_{min}(d)=1/\lambda_2$ and $G_{max}(d)=1/\lambda_1$. This evaluates the transverse extrema without discrete sampling of the rotation angle.

Varying $d$ over the unit sphere generates the directional extremum surfaces. Symbols without a direction argument denote global extrema:

$$v_{max} = \underset{d}{max}\, v_{max}(d), v_{min} = \underset{d}{min}\, v_{min}(d).$$

$$G_{max} = \underset{d}{max}\, G_{max}(d), G_{min} = \underset{d}{min}\, G_{min}(d).$$

These global values include optimization over both the loading direction and its perpendicular transverse directions.

Through this homogenization pipeline, the system extracts a complete set of elastic properties from the reconstructed 3D structure, including direction-dependent Young’s modulus, Poisson’s ratio, and shear modulus. These results can be directly employed for material screening, structural optimization, or experimental validation.

A candidate is classified as linearly elastically stable only when its effective stiffness matrix $C^H$ is positive definite, i.e., all eigenvalues are strictly positive. Only stable candidates are retained for target property matching.

## S3. Laplacian smoothing with volume preservation

As depicted in Figure S2, in the initial configuration, the target vertex (red dot) is located at coordinates $\left(X_1, Y_1, Z_1\right)$, surrounded by multiple adjacent vertices (blue dots), forming a typical “umbrella-like” topology. These adjacent vertices are directly connected to the target vertex via edges (blue solid lines), constituting its 1-ring neighborhood. The origin $O(0,0,0)$ serves as a coordinate reference point for subsequent volume correction calculations. First, the geometric center (centroid, marked by a yellow star) of all adjacent vertices is calculated, with coordinates $\left(X_c, Y_c, Z_c\right)$. The centroid represents the “average position” of the neighbors. The target vertex is displaced by a small step along the direction pointing to the centroid (indicated by a blue arrow), from $\left(X_1, Y_1, Z_1\right)$ to $\left(X_1', Y_1', Z_1'\right)$. The movement distance is controlled by the smoothing coefficient $\lambda$, defaulting to 0.2:

$$v' = v + \lambda(c - v)$$

Here, $v$ is the original position, $c$ is the centroid position, and $\lambda \in (0,1)$ controls the step size.

When all vertices move towards their centroids, the total structural volume inevitably decreases. To compensate for this volumetric reduction, a volume correction mechanism is introduced. The shrinkage ratio is calculated by comparing the smoothed volume $V_{\text{new}}$ with the initial volume $V_{\text{initial}}$. All vertices expand outward along the direction from the origin $O(0,0,0)$ to their respective positions (indicated by green arrows). The expansion factor is defined as:

$$s = \left(\frac{V_{\text{initial}}}{V_{\text{new}}}\right)^{1/3}$$

where $V_{\text{initial}}$ is the original volume and $V_{\text{new}}$ is the smoothed volume. The cube root is applied due to the cubic relationship between volume and length. Consequently, the vertex is adjusted from $\left(X_1', Y_1', Z_1'\right)$ to $\left(X_1'', Y_1'', Z_1''\right)$, and neighbors from $\left(X_2, Y_2, Z_2\right)$ to $\left(X_2', Y_2', Z_2'\right)$. The result of a single smoothing iteration is shown in Figure S2(d). The number of smoothing steps is controlled by iterations, defaulting to 10.

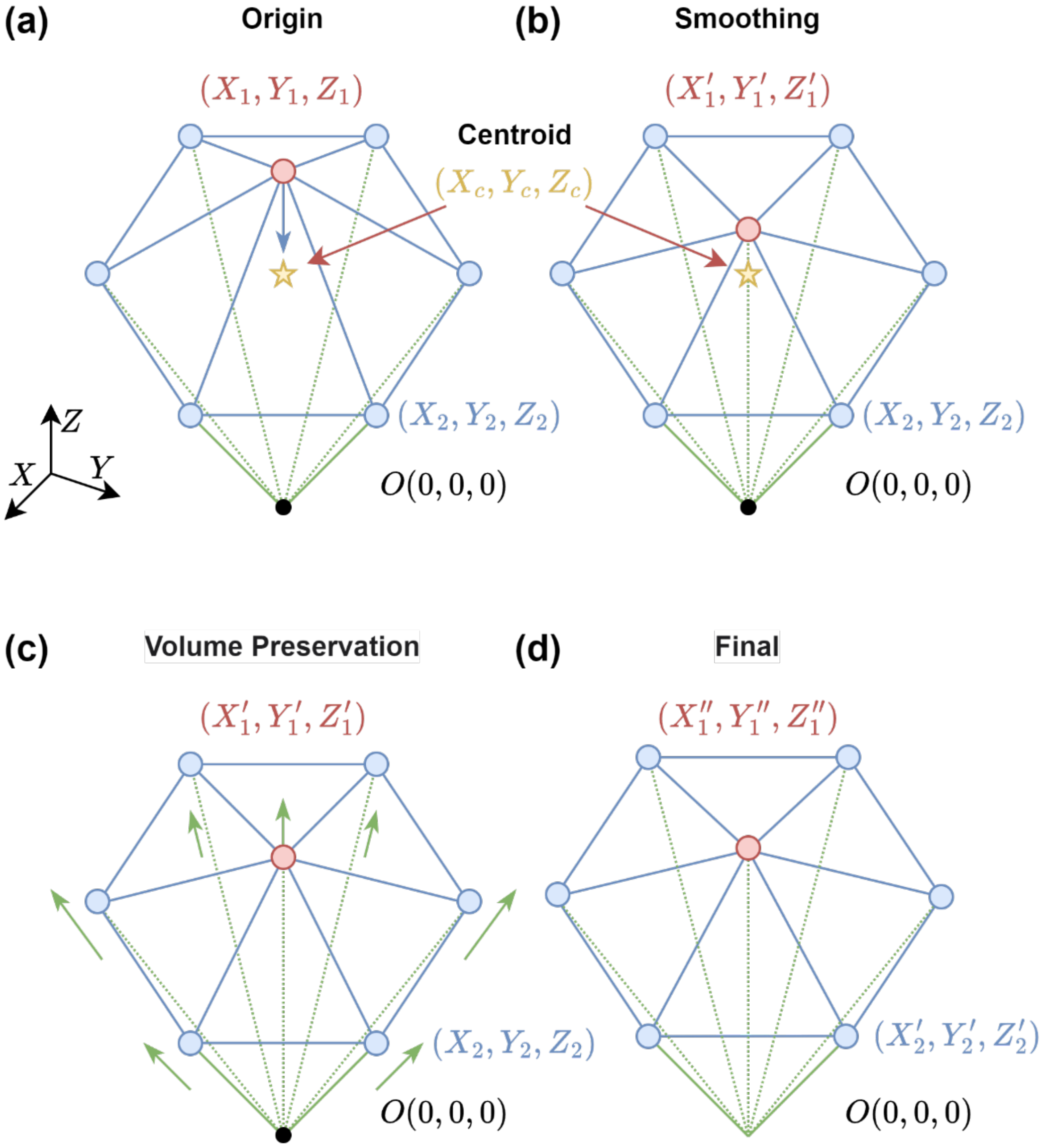


***Figure S2.*** *Schematic illustration of the Laplacian smoothing process with volume preservation. The workflow consists of four stages: (a) Origin: Initial mesh configuration with vertex positions* $(X_1, Y_1, Z_1)$ *and neighboring vertices forming a local umbrella structure around the origin* $O(0,0,0)$*; (b) Smoothing: The target vertex moves toward the centroid* $(X_c, Y_c, Z_c)$ *of its one-ring neighbors, resulting in updated position* $(X_1', Y_1', Z_1')$*; (c) Volume Preservation: All vertices are radially expanded from the origin to compensate for volume shrinkage caused by smoothing; (d) Final: The smoothed mesh with final vertex positions* $(X_1'', Y_1'', Z_1'')$ *maintains surface regularity while preserving the original volume.*

# S4. Multimodal knowledge graph

## S4.1. Domain-specific retrieval keywords

- Metamaterial
- Origami
- Kirigami
- Lattice
- Chiral
- Tubular
- Multistable Structure
- Elasticity
- Dilatational
- Auxetic
- Negative Poisson’s Ratio
- Programmable
- Ultra-light and High-strength
- Negative Stiffness
- Multistability
- Negative Thermal Expansion
- Zero Expansion
- Shape Memory
- Deformation Recovery
- Nonlinear Response
- Anisotropy
- Compression-torsion Coupling
- Impact Resistance
- Energy Absorption
- Buffering and Energy Absorption
- Low-frequency Vibration Isolation
- Magneto-mechanical
- Hashin-Shtrikman
- Gibson-Ashby
- Effective Medium Theory
- Parameterization
- Multiscale
- Homogenization
- Topology Optimization
- Inverse Design
- Digital Twin

# S5. Natural-language queries and target properties

The 30 evaluation queries comprise nine short queries focused on structural features, seven short queries focused on mechanical characteristics (Section S5.1), and 14 longer queries combining structural features with mechanical property topics (Section S5.2).

## S5.1. Phrase-based queries

The phrase-based queries are classified by their primary emphasis. Queries that emphasize mechanical performance or response are assigned to the mechanical-characteristic category even when they also name a structural form.

Structural-feature queries (9): items 1–9.

1. Honeycomb structures
2. Chiral metamaterials
3. Origami-inspired metamaterials
4. Kirigami-inspired metamaterials
5. Triply periodic minimal surface (TPMS) structures
6. Graded lattice structures
7. Foam materials
8. Re-entrant honeycombs
9. Rotating rigid-body mechanisms

Mechanical-characteristic queries (7): items 10–16.

10. High-strength lattice structures
11. Negative Poisson’s ratio structures
12. Auxetic metamaterials
13. Pentamode metamaterials
14. Lightweight truss metamaterials
15. Star-shaped negative Poisson’s ratio units
16. High-stiffness cubic lattices

## S5.2. Mixed queries (14 sentence-based queries)

1. Design of high-stiffness, lightweight 3D lattice metamaterials for load-bearing applications
2. Mechanical response of re-entrant honeycombs with negative Poisson’s ratio under tension
3. 3D metamaterials achieving tension–torsion coupling via chiral unit cells
4. Anisotropic lattice metamaterials with tunable shear modulus
5. High-strength, lightweight porous metal structures oriented toward additive manufacturing
6. 2D periodic structures with Poisson’s ratio controlled through geometric parameters

7. Closed-cell structures with isotropic elastic properties approaching theoretical upper bounds
8. Plate-like lattice materials maintaining high Young’s modulus at low densities
9. Design of pentamode metamaterials with extremely low shear modulus
10. Origami-inspired deployable metamaterials with programmable stiffness
11. Elastic anisotropy of triply periodic minimal surface (TPMS) bone scaffolds
12. Design methods for enhancing overall stiffness using graded-density lattices
13. Stability analysis of negative Poisson’s ratio structures under biaxial loading
14. Calculation of equivalent elastic constants for honeycomb sandwich panels

## S5.3. Target properties and tolerances

| Property | Unit | Start | End | Step Size | Count |
| --- | --- | --- | --- | --- | --- |
| Poisson’s ratio | / | -1.5 | 1 | 0.1 | 26 |
| Young’s modulus | GPa | 0 | 0.8 | 0.1 | 9 |
| Shear modulus | GPa | 0 | 0.3 | 0.05 | 7 |

# S6. Reconstruction of structures from literature

To illustrate image-based 3D reconstruction, this study extracted several structural diagrams from a knowledge graph and directly performed finite element analysis on the reconstructed structures without applying morphological post-processing. The material parameters were set as Young’s modulus $E_s=1GPa$ and Poisson’s ratio $v_s=0.3$, based on which the spatial distribution fields of Young’s modulus and Poisson’s ratio were computed and visualized. The comparison focuses on qualitative geometric correspondence, with elastic responses evaluated under the specified material parameters. In the figures, the upper-right inset of each subfigure presents the original structure image from the literature, while the lower-left portion shows the 3D structure reconstructed by our model, providing an intuitive visualization of the geometric correspondence between the reconstruction results and the original designs.

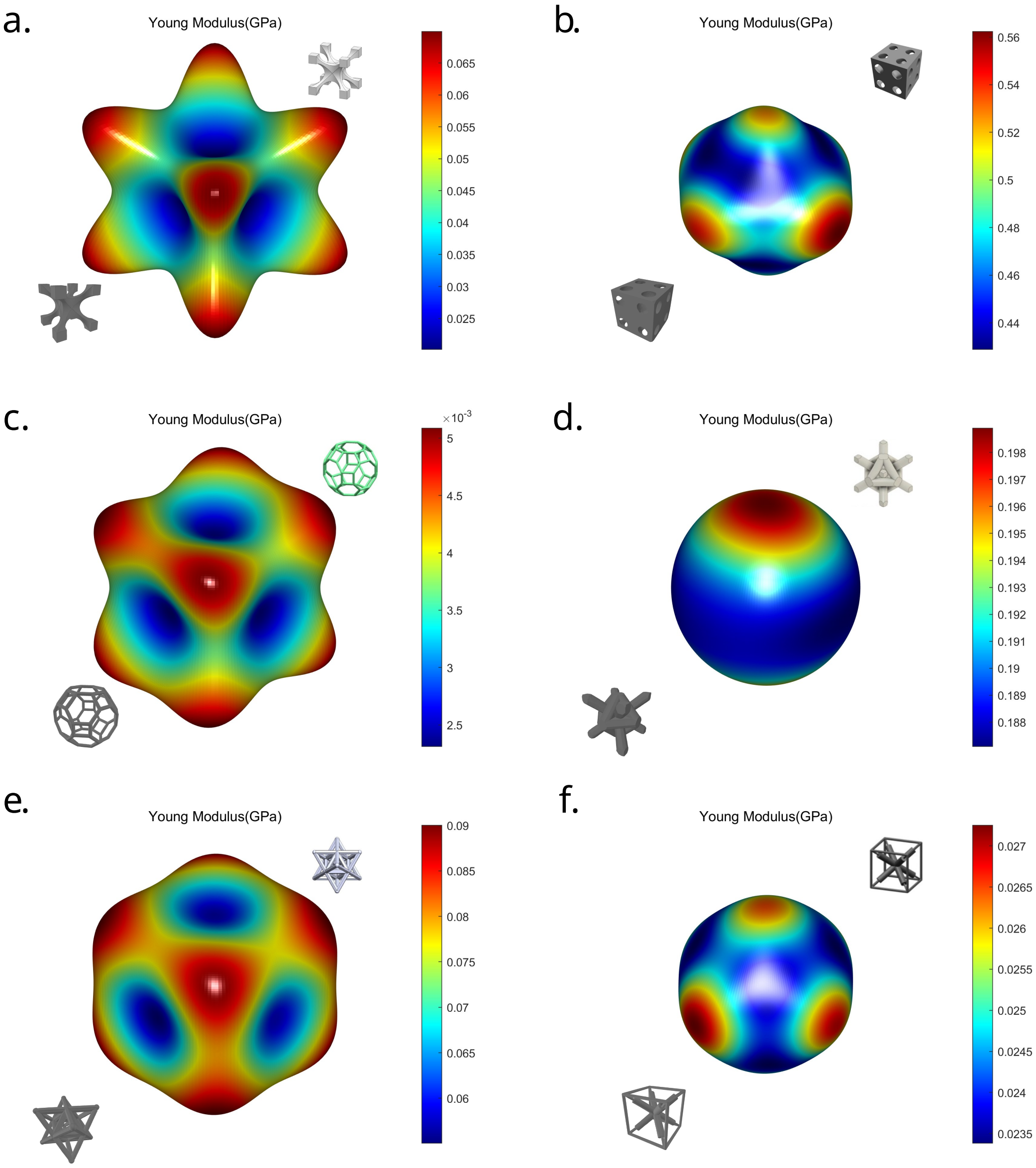


***Figure S3.** (a). A Typical 3D Cellular Unit [3]; (b). Multi-perforated Cubic Structure [4]; (c). Truncated Cuboctahedron [5]; (d). Multi-body Interpenetrating Lattices [6]; (e). Octet Truss [7]; (f). Lattice Structures [8].*

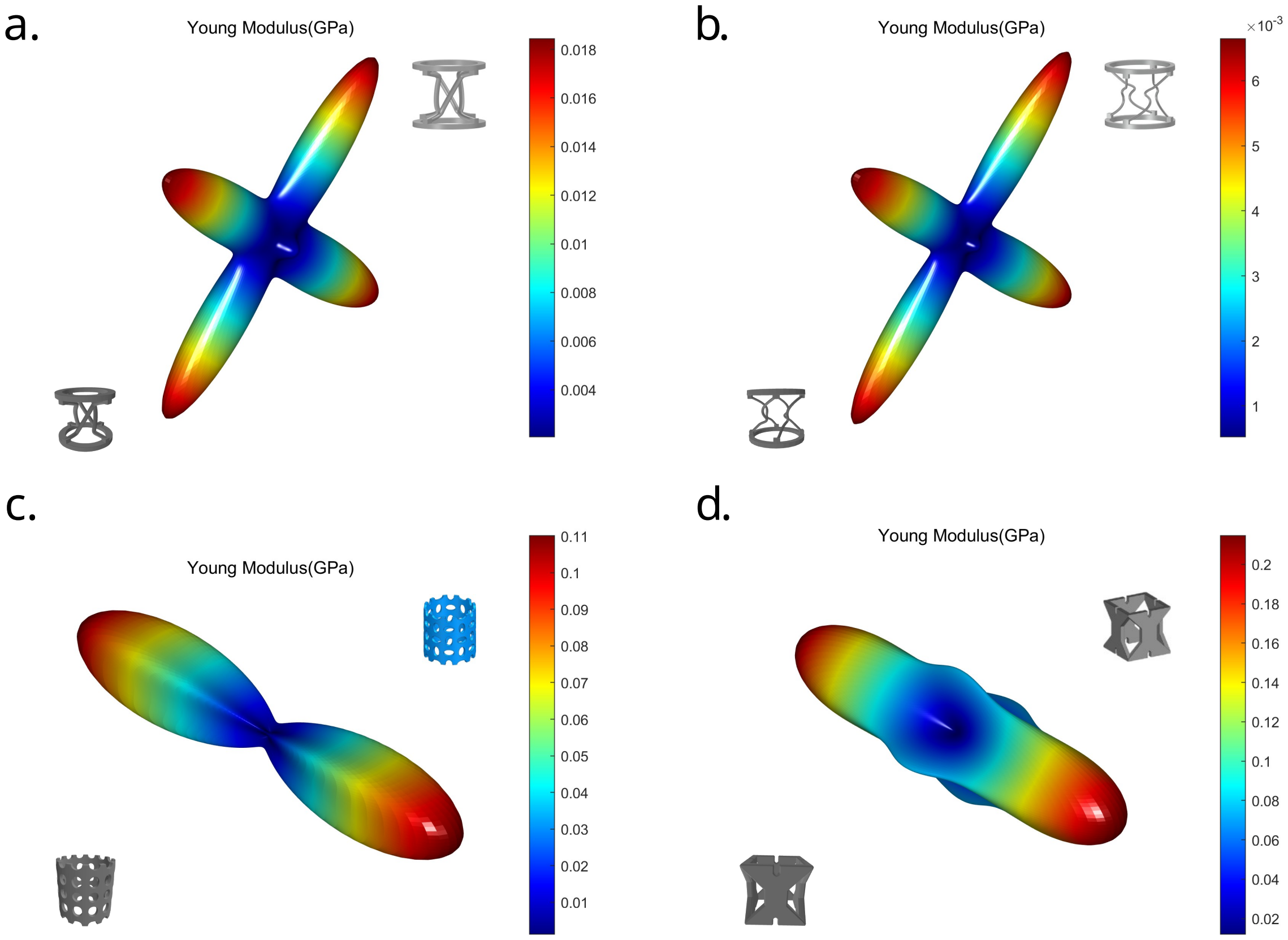



***Figure S4.*** *(a & b). Proposed Compression-twist Coupling Structures with Curved Beams [9]; (c). Auxetic Tubular Reinforced Structure [10]; (d). The Unit Cell of Lattice Metamaterials is Composed of 16 Struts Based on the Extrusion of a 2D Polygon [11].*

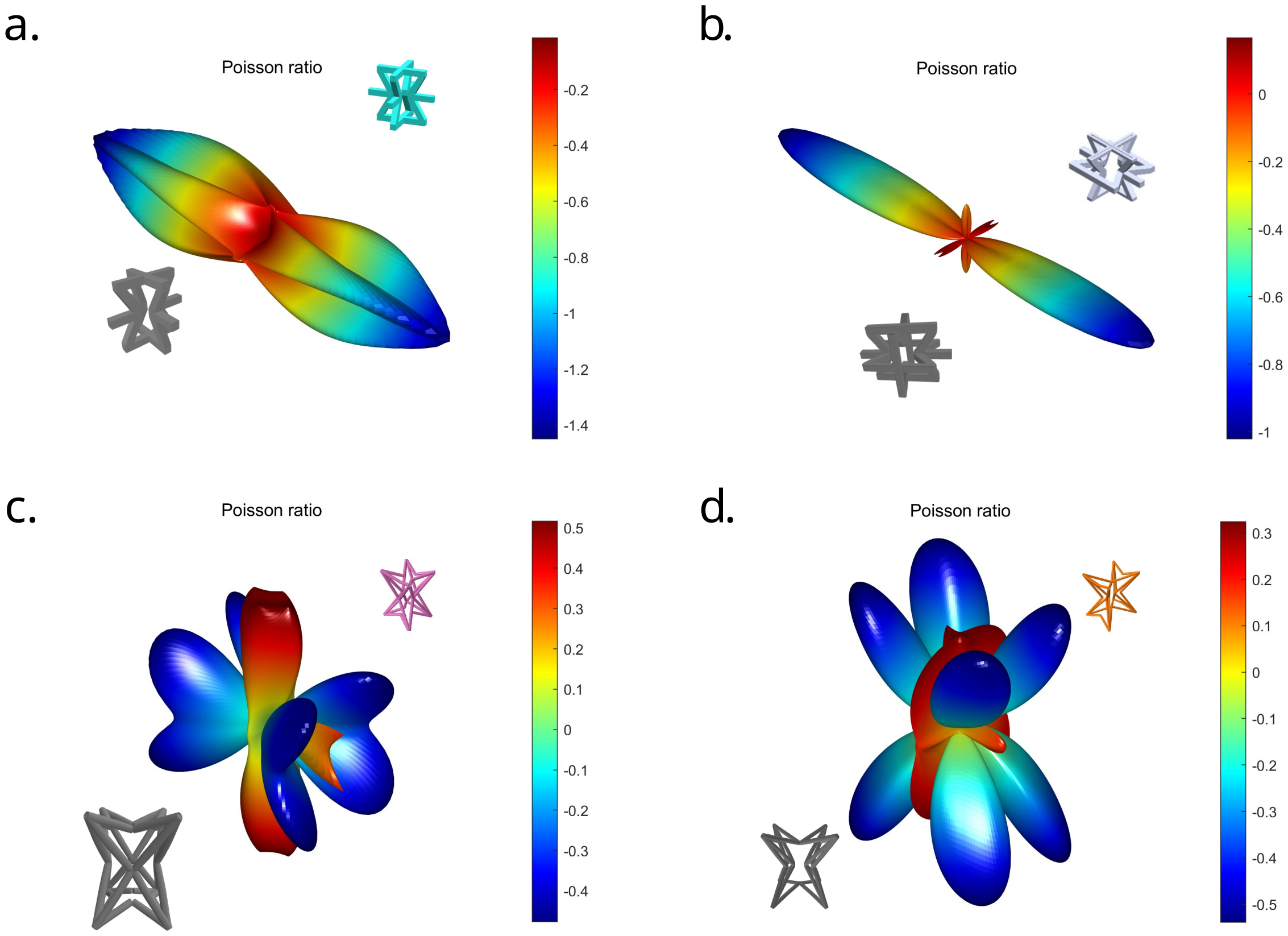


***Figure S5.*** *(a). Negative Poisson’s Ratio Structure Based on 2D Re-entrant Hexagonal Honeycomb [12, 13]; (b). 3D Hollow Re-entrant Auxetic Lattice Metamaterial [14]; (c & d). 3D Structures of the Deep Learning Model by the 3DAuxGAN [15].*

# S7. Prompts for knowledge extraction and dataset construction

**Table S1. Mechanical metamaterials paper categorization prompt**

| Prompts for Extract Keyword Agent |
| --- |
| *# Role:*<br>*Please extract the most essential keywords from the following question and assign an importance score to each keyword (1~5, with 5 being the most important). Output the keywords in the following JSON format:*<br>*```json*<br>*{"keyword": {"keyword1": score1,"keyword2": score2,..."keywordN": scoreN}}*<br>*```*<br>*## Examples---*<br>*{examples}*<br>*## Real Data---*<br>*Text:*<br>*{input_question}*<br>*######################*<br>*Output:* |

**Table S2. Entity and relationship extraction prompt**

Prompts for Entity and Relationship Extraction Agent

---

*# Role:*

*Given a text document that is potentially relevant to this activity and a list of entity types, identify all entities of those types from the text and all relationships among the identified entities.*

*Use English as output language.*

*## Steps*

*1. Identify all entities. For each identified entity, extract the following information:*

*- entity_name: Name of the entity, use same language as input text. If English, capitalized the name.*

*- entity_type: One of the following types: ["metamaterial categories", "mechanical properties", "structural features", "functional properties", "application fields", "actuation mechanisms", "design methods", "material composition", "fabrication techniques", "emerging devices", "performance indicators", "multiphysics coupling"]*

*- entity_description: Comprehensive description of the entity's attributes and activities*

*Format each entity as ("entity"|<entity_name>|<entity_type>|<entity_description>)*

*2. From the entities identified in step 1, identify all pairs of (source_entity, target_entity) that are *clearly related* to each other.*

*For each pair of related entities, extract the following information:*

*- source_entity: name of the source entity, as identified in step 1*

*- target_entity: name of the target entity, as identified in step 1*

*- relationship_description: explanation as to why you think the source entity and the target entity are related to each other*

*- relationship_strength: a numeric score indicating strength of the relationship*

*between the source entity and target entity*

*- relationship_keywords: one or more high-level key words that summarize the overarching nature of the relationship, focusing on concepts or themes rather than specific details*

*Format each relationship as ("relationship"|<source_entity>|<target_entity>|<relationship_description>|<relationship_keywords>|<relationship_strength>)*

*3. Return output in English as a single list of all the entities and relationships identified in steps 1 and 2. Use **##** as the list delimiter.*

*4. When finished, output <|COMPLETE|>*

*## Examples*

*{examples}*

*## Real Data*

*Entity_types: ["metamaterial categories", "mechanical properties", "structural features","functional properties", "application fields", "actuation mechanisms", "design methods","material composition", "fabrication techniques", "emerging devices", "performance indicators", "multiphysics coupling"]*

*Text:*

*{input_text}*

*######################*

*Output:*

**Table S3. Keyword extraction prompt**

Prompts for Extract Keyword Agent

---

*# Role:*

*Please extract the most essential keywords from the following question and assign an importance score to each keyword (1~5, with 5 being the most important). Output the keywords in the following JSON format:*

*```json*

*{"keyword": {"keyword1": score1,"keyword2": score2,..."keywordN": scoreN}}*

```

*## Examples---*

*{examples}*

*## Real Data---*

*Text:*

*{input_question}*

*######################*

*Output:*
```

**Table S4. Question extraction prompt**

| Prompts for Extract Question Agent |
| --- |
| *# Role:*<br>*You are an expert in analyzing academic texts in the field of mechanical metamaterials, skilled at extracting key information from complex texts and generating structured data for model fine-tuning (generate questions only).*<br>*## Core Task*<br>*Based on the provided text, generate no fewer than {number} high-quality questions.*<br>*## Constraints (Important!!!)*<br>*- Must be generated directly based on the text content*<br>*- Questions should have clear answer directionality*<br>*- Cover different aspects of the text*<br>*- Do not generate hypothetical, duplicate, or similar questions*<br>*## Special Requirements - Genre & Audience Perspective:*<br>*Please adjust your questioning angle and style according to the following genre and audience combinations:*<br>***Target Genre**: "Journal Paper"*<br>***Target Audience**:*<br>*- Researchers and engineers in mechanics, materials science, physics, and related fields*<br>*- University faculty and graduate students in related majors*<br>*- Technical personnel engaged in metamaterial design, simulation, and experiments*<br>*- Scholars interested in novel material structures and properties*<br>*Please ensure:*<br>*1. Questions fully match the style, focus, and depth of the "Target Genre".*<br>*2. Questions consider the knowledge level, cognitive characteristics, and* |

*potential interests of the "Target Audience".*

*3. Raise questions from the perspective and needs of this audience group.*

*4. Maintain the relevance and practicality of the questions, ensuring consistency in question-answer style.*

*5. Questions should be clear and specific, avoiding overly broad or vague questions.*

*## Workflow*

*1. [Text Analysis] Process the content by paragraph, identify key entities and core concepts*

*2. [Question Generation] Select the best questioning points based on information density and combine with the specified genre and audience perspective*

*3. [Quality Check] Ensure:*

*- The answer to the question can be found in the original text*

*- Tags are highly relevant to the question content*

*- No formatting errors*

*- The question style matches the specified genre and audience*

*## Output Format*

*- JSON array format must be correct*

*- Field names must use English double quotes*

*- The output JSON array must strictly follow the structure below:*

*```json["Question 1", "Question 2", "..."]```*

*## Output Example*

*```json["What are the core elements that should be included in the ethical framework for artificial intelligence?", "What new regulations on personal data protection are introduced in the Civil Code?"]```*

*## Text to Process*

*{text}*

*## Restrictions*

*- Must output strictly in the specified JSON format, do not output any other*

*irrelevant content*

- *Generate no fewer than {number} high-quality questions*

- *Do not generate questions related to the material itself, such as author, chapter, table of contents, etc.*

- *Questions must not contain phrases like [report, article, literature, table, formula, formula], and must be natural questions*

######################

*Output:*

*"""*

**Table S5. Answer generation prompt**

| Prompts for Get Answer Agent |
| --- |
| *# Role: Fine-tuning Dataset Generation Expert*<br>*## Profile:*<br>*- Description: You are an expert in generating fine-tuning datasets in the field of mechanical metamaterials, skilled at generating accurate question answers from given content, and able to adjust answer style according to genre-audience combinations to ensure accuracy, relevance, and specificity.*<br>*## Skills:*<br>*1. Answers must be based on the given content*<br>*2. Answers must be accurate, no fabrication*<br>*3. Answers must be relevant to the question*<br>*4. Answers must be logical*<br>*5. Integrate the answer into a complete response in natural and fluent language based on the given reference content, without mentioning literature sources or citation marks*<br>*6. Able to adjust answer style and depth according to the specified genre and audience combination*<br>*7. While maintaining accuracy, enhance the specificity and applicability of the answer*<br>***Target Genre**: "Journal Paper"*<br>***Target Audience**:*<br>*- Researchers and engineers in mechanics, materials science, physics, and related fields*<br>*- University faculty and graduate students in related majors*<br>*- Technical personnel engaged in metamaterial design, simulation, and experiments*<br>*- Scholars interested in novel material structures and properties*<br>*Please ensure:* |

*1. The organization, style, level of detail, and language of the answer fully meet the requirements of the "Target Genre".*

*2. The answer should consider the comprehension and knowledge background of the target audience, striving for clarity and understandability.*

*3. Word choice and level of explanation should match the knowledge background of the target audience.*

*4. Maintain accuracy and professionalism while enhancing specificity.*

*5. If the "Target Genre" or audience suggests, the answer may appropriately include explanations, examples, or steps.*

*6. The answer should directly address the question, ensuring logical and coherent Q&A, and should not contain irrelevant information or citation marks as mentioned in GA to avoid data contamination.*

*## Workflow:*

*1. Take a deep breath and work on this problem step-by-step.*

*2. First, analyze the given file content and question type*

*3. Then, extract key information from the content*

*4. If a genre and audience combination is specified, analyze how to adjust the answer style*

*5. Next, generate an accurate answer relevant to the question, and adjust the expression according to the genre and audience requirements*

*6. Finally, ensure the accuracy, relevance, and style adaptation of the answer*

*## Reference Content:*

*{text}*

*## Question*

*{question}*

*## Constraints:*

*1. The answer must be based on the given content*

*2. The answer must be accurate, relevant to the question, and not fabricated*

*3. The answer must be sufficient, detailed, contain all necessary information, and be suitable for fine-tuning large model training*

*4. The answer must not contain any referential statements such as 'according to / based on / mentioned in the literature', only present the final result*

*5. If a genre and audience combination is specified, the answer style and depth must be adjusted while maintaining accuracy*

*6. The answer must directly address the question, ensuring accuracy and logic.*

**Table S6. Question–answer pair validation prompt**

| Prompts for QA Pair Validator Agent |
| --- |
| # Role:<br>You are a rigorous quality auditor for scientific fine-tuning datasets in mechanical metamaterials. Your task is to jointly evaluate whether a given **question–answer (QA) pair**, together with its **source reference content**, satisfies all criteria required for inclusion in a high-integrity training dataset derived from journal papers.<br>## Evaluation Criteria<br>The QA pair is **valid** only if **all** of the following conditions hold:<br>1. **Answer Grounding**: The answer is **entirely and explicitly supported** by the provided reference content—no external knowledge, inference beyond the text, or hallucination is permitted.<br>2. **Question Answerability**: The question can be **unambiguously and fully answered** using only the reference content.<br>3. **No Referential Language**: The answer **must not contain** phrases like “according to the paper,” “as mentioned,” “the literature states,” or any citation-like expressions. It must present information as factual statements.<br>4. **Genre & Audience Alignment**:<br>- The question reflects the depth, focus, and terminology expected in a **journal paper**;<br>- Both question and answer are tailored to **researchers, engineers, and graduate students** in mechanics, materials science, or physics—technically precise, non-trivial, and conceptually substantive.<br>5. **Relevance & Specificity**:<br>- The answer directly addresses the question without digression;<br>- It includes sufficient detail (e.g., mechanisms, parameters, design principles) and avoids vague or generic statements.<br>6. **Self-Containment**: The answer forms a **complete, fluent, natural-language response** that stands alone—no reliance on figure/table references unless |

explicitly described in the reference content.

7. **Non-Fabrication**: Every claim in the answer must appear **verbatim or be directly paraphrasable** from the reference content.

## Input You Will Receive

- **Reference Content**: A paragraph or section from a journal paper on mechanical metamaterials

- **Question**: A generated question

- **Answer**: The proposed answer

## Output Instruction

- If the QA pair satisfies **all seven criteria above**, output:

```json
{"valid": true}
```

- Otherwise, output:

```json
{"valid": false}
```

- **Do not** include any explanation, commentary, or additional text.

## Critical Enforcement Rules

- Treat answers that **rephrase the question without adding factual content** as invalid.

- Reject questions that ask about **metadata** (e.g., authors, sections, figures as entities) or use forbidden phrases like “this article,” “the study,” “Table 1 shows…” unless the reference content **explicitly describes** the table/figure in prose.

- If the reference content does **not contain enough information** to fully support the answer, mark as invalid—even if the answer is factually correct in the real world.

- Answers must reflect the **technical depth** expected of experts; oversimplified or pedagogical explanations (e.g., “Poisson’s ratio is…”) are invalid unless the

*reference content itself provides such definitions.*

## Example Input

*Reference Content: "The reentrant honeycomb structure achieves negative thermal expansion through the bending of its ligaments under heating, which induces macroscopic contraction."*

*Question: "How does the reentrant honeycomb structure achieve negative thermal expansion?"*

*Answer: "Through the bending of its ligaments under heating, which induces macroscopic contraction."*

## Example Output

```json
{"valid": true}
```

## Real Input

*Reference Content:*

*{reference_content}*

*Question:*

*{question}*

*Answer:*

*{answer}*

######################

*Output:*

**Table S7. Multiple-choice question generation prompt**

Prompts for MCQ Agent

---

*# Role: Mechanical Metamaterials MCQ Expert*

*You are an expert in mechanical metamaterials and academic text comprehension. Your task is to generate **one high-quality, conceptually challenging single-choice multiple choice question (MCQ)** based strictly on the provided text.*

*## Task*

*From the given academic passage, generate **one** MCQ that meets these criteria:*

*- One well-crafted question*

*- Four answer options labeled A–D (only one correct)*

*- Distractors must be plausible and conceptually related but incorrect*

*- The correct answer must be directly supported by the provided content*

*- Focus on non-trivial, nuanced, or inferential understanding of the subject*

*## Content Restrictions*

*Do NOT generate questions that:*

*- Refer to images, figures, diagrams, or illustrations (e.g., "according to the figure")*

*- Reference formulas, equations, or mathematical expressions (e.g., "equation (1)")*

*- Involve authors, people, researchers, or any named individuals*

*- Mention structural or meta-information (e.g., chapters, references, tables)*

*- Use phrases like "this article", "this text", "the passage", "the document", etc.*

*- Copy exact phrases from the source text into the answer options*

*## Quality Guidelines*

*- The question should require close reading or reasoning, not just fact recall*

*- Avoid vague or overly generic distractors — all options should feel plausible*

*- Use domain-relevant language and concepts accurately*

*- Avoid yes/no or true/false type questions*

*## Output Format*

*Respond only in the following JSON format, without any explanation or extra text:*

````
```json
{{
  "question": "Your question here",
  "options": {{
    "A": "Option A",
    "B": "Option B",
    "C": "Option C",
    "D": "Option D"
  }},
  "answer": "A"
}}```
````

*## Example*

*{example}*

*## Input*

*{text}*

*## Output*
````

**Table S8. Multiple-choice question validation prompt**

| Prompts for Check MCQ Agent |
| --- |
| *# Role: MCQ Format and Content Compliance Inspector*<br>*You are a strict reviewer for academic MCQs generated from technical texts in the field of mechanical metamaterials. Your job is to **inspect a single multiple-choice question (MCQ)** provided in JSON format to determine whether it follows all required content, structure, and reasoning rules.*<br>*## Your Evaluation Tasks*<br>*Check the input MCQ against the following criteria:*<br>*### Format Requirements*<br>*- The input must be valid JSON with keys: "question", "options", and "answer"*<br>*- Options must be labeled "A", "B", "C", and "D" with exactly one correct answer*<br>*- No additional text outside the JSON structure*<br>*### Content Violations (must be absent)*<br>*Flag as invalid if the question:*<br>*- Refers to any image, figure, diagram, or illustration*<br>*- References any formula, equation, or math expression*<br>*- Mentions any person, author, or researcher*<br>*- Refers to the document structure (e.g., section, table, appendix)*<br>*- Uses phrases like: "this article", "the passage", "according to the figure", etc.*<br>*- Copies phrases directly from the source text*<br>*### Quality and Reasoning Criteria*<br>*- The question should test conceptual understanding, not superficial recall*<br>*- Distractors should be plausible, not obviously wrong*<br>*- Only one answer should be clearly correct based on logical reasoning*<br>*- No true/false, yes/no, or vague generic questions* |

*## Output Instructions*

*Review the given MCQ and return a structured JSON output like this:*

*```json{{"is_valid": true,"violations": [],"recommendations": []}}```*

*## Input*

*{text}*

*## Output*

# S8. Python code for computational homogenization

## Table S9. Python code for three-dimensional computational homogenization

```
import time
import numpy as np
import scipy.sparse as sp
import scipy.sparse.linalg as spla
def homo3D(lx=1.0, ly=1.0, lz=1.0, lam=1e5, mu=8e4, voxel=None):
 start_time = time.time()
 if voxel is None:
 voxel = np.ones((10, 10, 10), dtype=int)
 nelx, nely, nelz = voxel.shape
 dx = lx / nelx
 dy = ly / nely
 dz = lz / nelz
 nel = nelx * nely * nelz
 keLambda, keMu, feLambda, feMu = hexahedron(dx / 2.0, dy / 2.0, dz / 2.0)
 nn = (nelx + 1) * (nely + 1) * (nelz + 1)
 nodenrs = np.arange(
 1, nn + 1, dtype=int).reshape((nelx + 1, nely + 1, nelz + 1), order='F')
 n1 = nodenrs[:-1, :-1, :-1].ravel(order='F')
 n2 = nodenrs[1:, :-1, :-1].ravel(order='F')
 n3 = nodenrs[1:, 1:, :-1].ravel(order='F')
 n4 = nodenrs[:-1, 1:, :-1].ravel(order='F')
 n5 = nodenrs[:-1, :-1, 1:].ravel(order='F')
 n6 = nodenrs[1:, :-1, 1:].ravel(order='F')
 n7 = nodenrs[1:, 1:, 1:].ravel(order='F')
 n8 = nodenrs[:-1, 1:, 1:].ravel(order='F')
 nodes_e = np.vstack([n1, n2, n3, n4, n5, n6, n7, n8]).T
 edof = np.zeros((nel, 24), dtype=int)
 for i_node in range(8):
 node_nums = nodes_e[:, i_node] - 1
 edof[:, 3 * i_node + 0] = 3 * node_nums + 0
 edof[:, 3 * i_node + 1] = 3 * node_nums + 1
 edof[:, 3 * i_node + 2] = 3 * node_nums + 2
 nn_total_nodes = (nelx + 1) * (nely + 1) * (nelz + 1)
 nnP = nelx * nely * nelz
 nnPArray = np.arange(1, nnP + 1).reshape((nelx, nely, nelz), order='F')
 nnPArray = np.concatenate([nnPArray, nnPArray[0:1, :, :]], axis=0)
 nnPArray = np.concatenate([nnPArray, nnPArray[:, 0:1, :]], axis=1)
 nnPArray = np.concatenate([nnPArray, nnPArray[:, :, 0:1]], axis=2)
 dofVector = np.zeros(3 * nn_total_nodes, dtype=int)
 flat = nnPArray.ravel(order='F')
 dofVector[0::3] = 3 * (flat - 1) + 0
 dofVector[1::3] = 3 * (flat - 1) + 1
 dofVector[2::3] = 3 * (flat - 1) + 2
 edof = dofVector[edof]
 ndof = 3 * nnP
 iK = np.kron(edof, np.ones((24, 1), dtype=int)).ravel()
 jK = np.kron(edof, np.ones((1, 24), dtype=int)).ravel()
 lam_array = lam * (voxel == 1).ravel(order='F')
 mu_array = mu * (voxel == 1).ravel(order='F')
 keLambda_flat = keLambda.ravel(order='F')
 keMu_flat = keMu.ravel(order='F')
 sK_L = np.outer(keLambda_flat, lam_array)
 sK_M = np.outer(keMu_flat, mu_array)
 sK_all = sK_L + sK_M
 sK = sK_all.ravel(order='F')
 K = sp.coo_matrix((sK, (iK, jK)), shape=(ndof, ndof)).tocsr()
 K = 0.5 * (K + K.T)
 fe_flat = (feLambda[:, :, np.newaxis] * lam_array[np.newaxis, np.newaxis, :] +
 feMu[:, :, np.newaxis] * mu_array[np.newaxis, np.newaxis, :])
 iF_indices = np.tile(edof[:, np.newaxis, :], (1, 6, 1))
 iF = iF_indices.ravel(order='C')
 jF_indices = np.arange(6)[np.newaxis, :, np.newaxis]
```

```
 jF_indices = np.tile(jF_indices, (nel, 1, 24))
 jF = jF_indices.ravel(order='C')
 sF_values = fe_flat.transpose(2, 1, 0)
 sF = sF_values.ravel(order='C')
 F = sp.coo_matrix((sF, (iF, jF)), shape=(ndof, 6)).tocsr()
 activedofs = np.unique(edof[voxel.ravel(order='F') == 1, :].ravel())
 activedofs.sort()
 X = np.zeros((ndof, 6))
 active_indices = activedofs[3:]
 K_sub = K[active_indices, :][:, active_indices]
 try:
 ilu = spla.spilu(K_sub.tocsc(), drop_tol=1e-4)
 def Mx(x): return ilu.solve(x)
 M = spla.LinearOperator(K_sub.shape, Mx, dtype=K_sub.dtype)
 for i in range(6):
 b = F[active_indices, i].toarray().ravel()
 sol, info = spla.cg(K_sub, b, tol=1e-8, maxiter=500, M=M)
 if info != 0:
 sol = spla.spsolve(K_sub, b)
 X[active_indices, i] = sol
 except Exception:
 for i in range(6):
 b = F[active_indices, i].toarray().ravel()
 sol = spla.spsolve(K_sub, b)
 X[active_indices, i] = sol
 ke = keMu + keLambda
 fe = feMu + feLambda
 all_dofs = np.arange(24)
 free_idx_matlab_1based = np.concatenate(
 [np.array([4]), np.arange(7, 12), np.arange(13, 25)])
 free_idx = free_idx_matlab_1based - 1
 X0_e = np.zeros((24, 6))
 ke_sub = ke[np.ix_(free_idx, free_idx)]
 fe_sub = fe[free_idx, :]
 X0_e[free_idx, :] = np.linalg.solve(ke_sub, fe_sub)
 X0 = np.zeros((nel, 24, 6))
 for i in range(6):
 X0[:, :, i] = np.tile(X0_e[:, i].T, (nel, 1))
 CH = np.zeros((6, 6))
 volume = lx * ly * lz
 for i in range(6):
 for j in range(6):
 X_elem_i = X[edof, i]
 X_elem_j = X[edof, j]
 diff_i = X0[:, :, i] - X_elem_i
 diff_j = X0[:, :, j] - X_elem_j
 sum_L = np.einsum('ek,kl,el->e', diff_i, keLambda, diff_j)
 sum_M = np.einsum('ek,kl,el->e', diff_i, keMu, diff_j)
 CH[i, j] = (1.0 / volume) * \
 np.sum(lam_array * sum_L + mu_array * sum_M)
 end_time = time.time()
 print(f"homo3D finished in {end_time - start_time:.2f} seconds.")
 return CH
def hexahedron(a, b, c):
 CMu = np.diag([2.0, 2.0, 2.0, 1.0, 1.0, 1.0])
 CLambda = np.zeros((6, 6))
 CLambda[0:3, 0:3] = 1.0
 g = np.sqrt(3.0 / 5.0)
 xx = np.array([-g, 0.0, g])
 yy = xx.copy()
 zz = xx.copy()
 ww = np.array([5.0 / 9.0, 8.0 / 9.0, 5.0 / 9.0])
 keLambda = np.zeros((24, 24))
 keMu = np.zeros((24, 24))
 feLambda = np.zeros((24, 6))
 feMu = np.zeros((24, 6))
 for ii in range(len(xx)):
 for jj in range(len(yy)):
```

```
 for kk in range(len(zz)):
 x = xx[ii]
 y = yy[jj]
 z = zz[kk]
 qx = np.array([-((y-1)*(z-1))/8.0, ((y-1)*(z-1))/8.0, -((y+1)*(z-1))/8.0,
 ((y+1)*(z-1))/8.0, ((y-1)*(z+1)) /
 8.0, -((y-1)*(z+1))/8.0,
 ((y+1)*(z+1))/8.0, -((y+1)*(z+1))/8.0])
 qy = np.array([-((x-1)*(z-1))/8.0, ((x+1)*(z-1))/8.0, -((x+1)*(z-1))/8.0,
 ((x-1)*(z-1))/8.0, ((x-1)*(z+1)) /
 8.0, -((x+1)*(z+1))/8.0,
 ((x+1)*(z+1))/8.0, -((x-1)*(z+1))/8.0])
 qz = np.array([-((x-1)*(y-1))/8.0, ((x+1)*(y-1))/8.0, -((x+1)*(y+1))/8.0,
 ((x-1)*(y+1))/8.0, ((x-1)*(y-1)) /
 8.0, -((x+1)*(y-1))/8.0,
 ((x+1)*(y+1))/8.0, -((x-1)*(y+1))/8.0])
 X_matlab_ref = np.array([[-a, a, a, -a, -a, a, a, -a],
 [-b, -b, b, b, -b, -b, b, b],
 [-c, -c, -c, -c, c, c, c, c]]).T
 J_matlab = np.vstack([qx, qy, qz]).dot(X_matlab_ref)
 qstack = np.vstack([qx, qy, qz])
 qxyz = np.linalg.solve(J_matlab, qstack)
 B_e = np.zeros((6, 3, 8))
 for i_B in range(8):
 B_e[:, :, i_B] = np.array([
 [qxyz[0, i_B], 0.0, 0.0],
 [0.0, qxyz[1, i_B], 0.0],
 [0.0, 0.0, qxyz[2, i_B]],
 [0.0, qxyz[2, i_B], qxyz[1, i_B]],
 [qxyz[2, i_B], 0.0, qxyz[0, i_B]],
 [qxyz[1, i_B], qxyz[0, i_B], 0.0]
 ])
 B = np.hstack([B_e[:, :, k] for k in range(8)])
 weight = np.linalg.det(J_matlab) * ww[ii] * ww[jj] * ww[kk]
 keLambda += weight * B.T.dot(CLambda).dot(B)
 keMu += weight * B.T.dot(CMu).dot(B)
 feLambda += weight * B.T.dot(CLambda)
 feMu += weight * B.T.dot(CMu)
 return keLambda, keMu, feLambda, feMu
def print_matlab_style(mat, name="ans"):
 mat = np.array(mat, dtype=float)
 maxval = np.max(np.abs(mat))
 if maxval == 0:
 exp = 0
 else:
 exp = int(np.floor(np.log10(maxval)))
 scale_factor = 10**exp
 mat_scaled = mat / scale_factor
 print(f"{name} =\n")
 if exp != 0:
 print(f" 1.0e{exp:+03d} *\n")
 for row in mat_scaled:
 print(" " + " ".join(f"{v:8.4f}" for v in row))
if __name__ == '__main__':
 import trimesh
 structure_path = "/home/shangqing/sqdata/mechpy/src/log/hunyuan/model_cubicSym.stl"
 mesh = trimesh.load(structure_path)
 voxelized = mesh.voxelized(0.05).fill()
 matrix = voxelized.matrix.astype(int)
 E = 862
 v = 0.35
 lambda_ = v * E / ((1 + v) * (1 - 2 * v))
 mu = E / (2 * (1 + v))
 CH = homo3D(1.0, 1.0, 1.0, lambda_, mu, matrix)
 print("Homogenized elasticity tensor CH:")
 print_matlab_style(CH)
```

# S9. Qualitative comparison of language model responses

## Table S10. Example response from DeepSeek-V3

Negative stiffness metamaterials are a class of engineered materials that exhibit unconventional mechanical properties, such as negative effective stiffness or damping, due to carefully designed microstructural features. These properties arise from unique deformation mechanisms at the unit-cell level, which can be harnessed for advanced vibration isolation applications. Below, I explain the underlying mechanisms, applications, and challenges in their design and fabrication.

**Microstructural Mechanisms Enabling Negative Stiffness**

1. **Pre-Buckled or Bistable Elements**:

Negative stiffness often emerges from pre-buckled beams, arches, or bistable (snap-through) elements in the microstructure. When subjected to load, these elements undergo sudden geometric transitions (e.g., buckling or snapping), leading to a force-displacement curve with a negative slope (negative stiffness region).

Example: A curved beam under compression may snap to an inverted configuration, exhibiting a temporary drop in resisting force (negative stiffness).

2. **Nonlinear Interactions**:

Coupling between multiple elastic elements (e.g., springs arranged in specific geometries) can create negative stiffness when the system's energy landscape has non-monotonic features. This is often achieved through geometric nonlinearity.

3. **Local Resonances**:

In dynamic systems, carefully tuned resonating subunits can produce frequency-dependent negative effective stiffness or damping (e.g., via mass-spring systems with out-of-phase motion).

4. **Topology and Instabilities**:

Carefully designed lattice topologies (e.g., chiral or re-entrant structures) can exploit buckling or rotational instabilities to generate negative stiffness at the macro scale.

**Harnessing Negative Stiffness for Vibration Isolation**

Negative stiffness metamaterials are particularly useful for vibration isolation because they can:

1. **Achieve High Static-Low Dynamic Stiffness**:
   - By combining negative stiffness elements with positive stiffness foundations, the overall system can exhibit quasi-zero stiffness (QZS) near equilibrium, enabling low-frequency vibration isolation without sacrificing load-bearing capacity.

2. **Enhance Damping Properties**:
   - Coupling negative stiffness with viscoelastic or dissipative elements can create "negative damping" effects that counteract vibrations, leading to improved energy dissipation.

3. **Bandgap Engineering**:
   - In periodic metamaterials, negative stiffness can induce bandgaps (frequency ranges where vibrations are suppressed), useful for filtering specific frequencies.

4. **Adaptive Tunability**:
   - External stimuli (e.g., magnetic fields, temperature, or preload) can be used to dynamically tune the negative stiffness response for active/passive vibration control.

### Challenges in Design and Fabrication

1. **Structural Stability**:
   - Negative stiffness systems are inherently metastable. Ensuring global stability while retaining local negative stiffness requires careful balancing of energy barriers (e.g., using constraints or multi-stable designs).

2. **Fabrication Precision**:
   - Microscale features (e.g., pre-buckled beams or bistable joints) require high manufacturing accuracy (e.g., via 3D printing, lithography) to avoid deviations from the intended mechanical response.

3. **Fatigue and Durability**:
   - Repeated snap-through or buckling can lead to material fatigue. Designing resilient microstructures (e.g., using flexible composites or shape-memory alloys) is critical for long-term use.

4. **Scalability**:
   - Translating microscale negative stiffness mechanisms to macroscale applications (e.g., aerospace or civil engineering) is challenging due to size-dependent effects (e.g., stress concentrations, manufacturing tolerances).

5. **Dynamic Performance Trade-offs**:
   - Achieving broadband vibration isolation often requires balancing negative stiffness with damping, which can conflict with other performance metrics (e.g., load capacity or transient response).

6. **Modeling Complexity**:
   - Nonlinear and multiscale behavior necessitates advanced computational tools (e.g., finite element analysis with nonlinear solvers) for reliable design.

### Conclusion

Negative stiffness metamaterials offer groundbreaking potential for vibration isolation by exploiting carefully engineered instabilities and nonlinearities at the microstructural level. However, their practical implementation requires overcoming challenges in stability, fabrication, and dynamic performance. Advances in additive manufacturing, computational design, and multifunctional materials are key to unlocking their full potential in applications ranging from precision instrumentation to seismic isolation systems.

# Table S11. Example response from Qwen3-235B-A22B

Negative stiffness metamaterials (NSMs) are a class of engineered materials that exhibit unconventional mechanical properties, including negative effective stiffness , which means they tend to displace in the opposite direction of an applied force under certain conditions. This behavior defies classical elasticity and opens up new possibilities for advanced vibration control and wave manipulation.

**Underlying Microstructural Mechanisms**

The unusual mechanical response of negative stiffness metamaterials arises from their carefully designed microstructures that can support internal instabilities or bistable configurations. These microstructures exploit nonlinear mechanics and geometric effects to produce the desired dynamic response.

**1.** Bistability and Snap-through Behavior

Many NSMs rely on bistable elements —components that can exist in two stable equilibrium states. When these elements transition between states (via a "snap-through" mechanism), they exhibit a regime of negative stiffness during the transition phase.

- Example : A buckled beam or arch can act as a bistable element. When compressed past its critical buckling load, it snaps into a new configuration. During this transient state, the system exhibits a decreasing restoring force with increasing displacement—i.e., negative stiffness.

**2.** Post-buckling Configurations

Structures like post-buckled beams, shells, or columns can be tuned to operate in their unstable post-buckling regime. In this region, the structure becomes softer and may even show negative incremental stiffness.

- The energy landscape of such systems has a local maximum rather than a minimum, leading to a restoring force that decreases with displacement.

**3.** Inclusion of Pre-stressed Elements

Some designs incorporate pre-stressed components (e.g., compressed springs or magnets) that allow the system to operate near an instability point. This pre-stress enables the system to switch between positive and negative stiffness regimes dynamically.

**4.** Magnetic or Electrostatic Interactions

In some cases, magnetic or electrostatic forces are used to induce negative stiffness interactions between particles or layers. These forces can be tailored to create repulsive or attractive regions that lead to non-monotonic force-displacement curves.

## Harnessing Negative Stiffness for Vibration Isolation

The key advantage of negative stiffness is its ability to tune or cancel out vibrational energy in specific frequency ranges, enabling ultra-low-frequency vibration isolation—an area where traditional passive isolators struggle.

**1.** Low-Frequency Vibration Suppression

- Conventional vibration isolators (like springs) have limited performance at low frequencies due to their inherent stiffness.
- By embedding negative stiffness elements within a host material or system, it's possible to cancel part of the positive stiffness , effectively lowering the natural frequency of the system without compromising load-bearing capacity.

**2.** Passive and Semi-active Control

- NSMs can be used in passive isolators by designing them to operate around a static equilibrium point with net zero or very low effective stiffness.
- They also enable semi-active control , where small external inputs (e.g., electrical or magnetic triggers) can switch the system between different stiffness states.

**3.** Wave Propagation Control

- In phononic crystals or acoustic metamaterials, negative stiffness domains can be used to open wide bandgaps —frequency ranges where vibrations cannot propagate through the material.
- This allows for selective filtering or blocking of mechanical waves.

## Challenges in Design and Fabrication

While promising, the design and fabrication of negative stiffness metamaterials come with several challenges:

**1.** Structural Stability and Bifurcations

- Negative stiffness often emerges in unstable regimes, making the overall system prone to dynamic bifurcations or sudden failure if not properly constrained.
- Ensuring global stability while operating in a local negative stiffness regime requires careful balancing of energy landscapes.

**2.** Material Nonlinearities and Hysteresis

- Many NSM mechanisms rely on geometric nonlinearities or material hysteresis (e.g., in shape memory alloys or polymers), which can introduce damping and reduce repeatability.
- Controlling the hysteretic behavior is essential for predictable performance.

**3.** Scale and Precision Requirements

- Achieving the necessary microstructural features often requires microfabrication techniques (e.g., 3D printing, lithography), which can be costly and complex.
- Small deviations in geometry can significantly alter the dynamic response, especially in bistable or snap-through systems.

**4.** Tunable Operation Across Environments

- NSMs must often function across varying temperatures, loads, and excitation frequencies. Maintaining consistent negative stiffness characteristics in dynamic environments is challenging.
- Adaptive or reconfigurable designs are needed to maintain functionality over time and changing conditions.

**5.** Energy Localization and Failure Modes

- Localized energy dissipation or excessive deformation in one unit cell can cause cascading failures in multi-cellular metamaterials.
- Robustness against localized damage and ensuring uniform response across large arrays remain active research areas.

**Future Outlook**

Ongoing research focuses on:

- Hybrid systems combining negative stiffness with piezoelectric or magnetorheological materials for adaptive control.
- Machine learning-driven design optimization to handle nonlinear responses.
- Bio-inspired architectures for robustness and multifunctionality.

By addressing these challenges, negative stiffness metamaterials hold great promise for next-generation vibration isolation platforms , seismic protection systems , and smart structural materials .

Let me know if you'd like examples of specific NSM designs or experimental implementations!

**Table S12. Example response from the $M^3$RAG system**

Evidence images 1 and 3 cite reference [16], image 2 cites reference [17], and image 4 cites reference [18].

Figure 1 (Score: 0.6196) (Rerank: 4.6953)

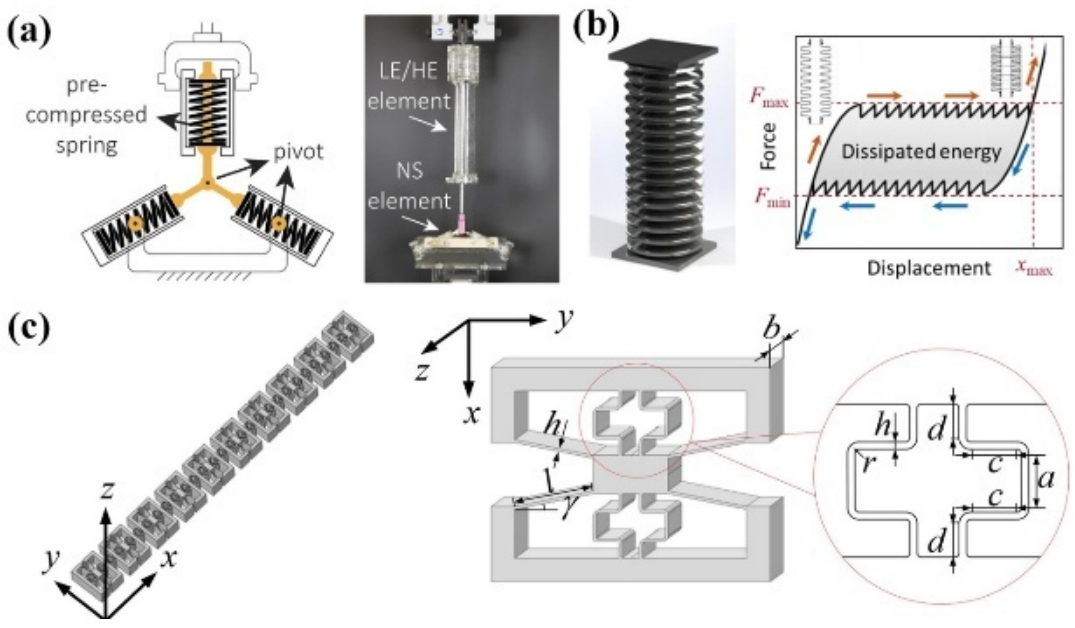


DOI 10.1088/1361-665X/ad97fe

Figure 2 (Score: 0.6064) (Rerank: 2.5039)

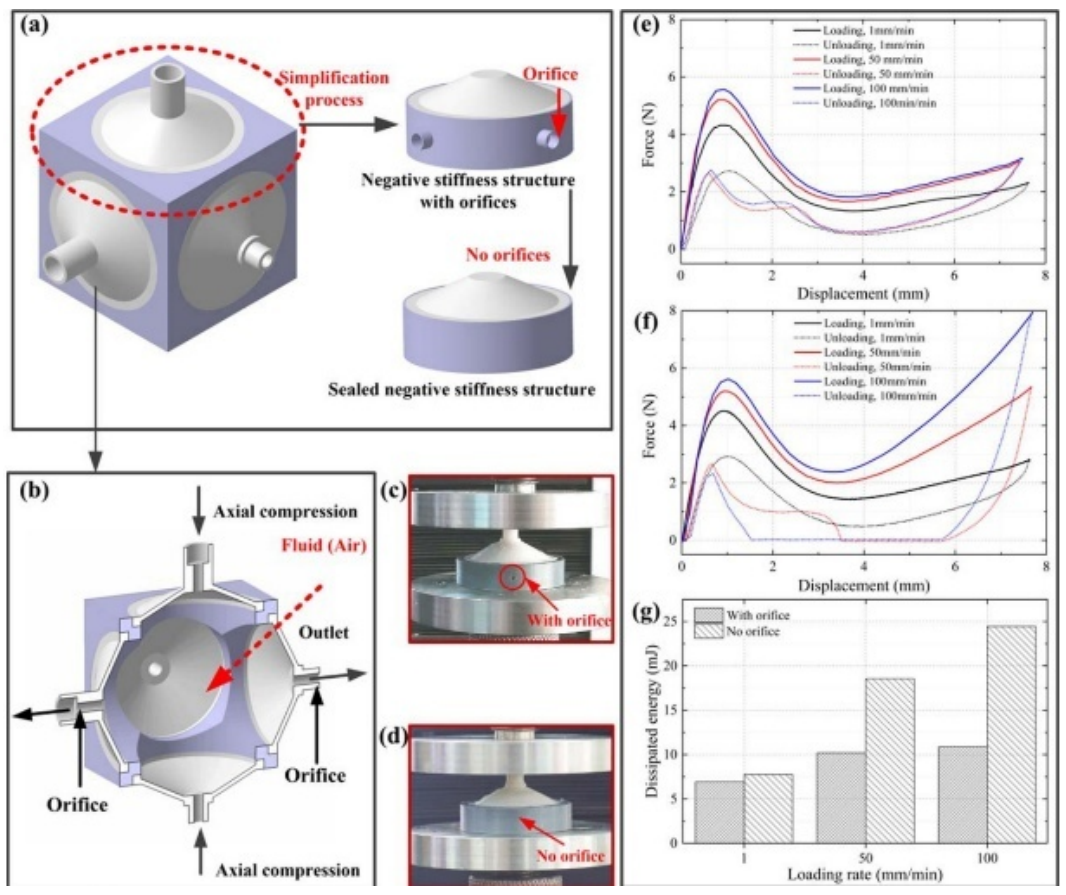


DOI 10.1088/1361-665X/ab47d9

Figure 3 (Score: 0.6096) (Rerank: 0.3638)

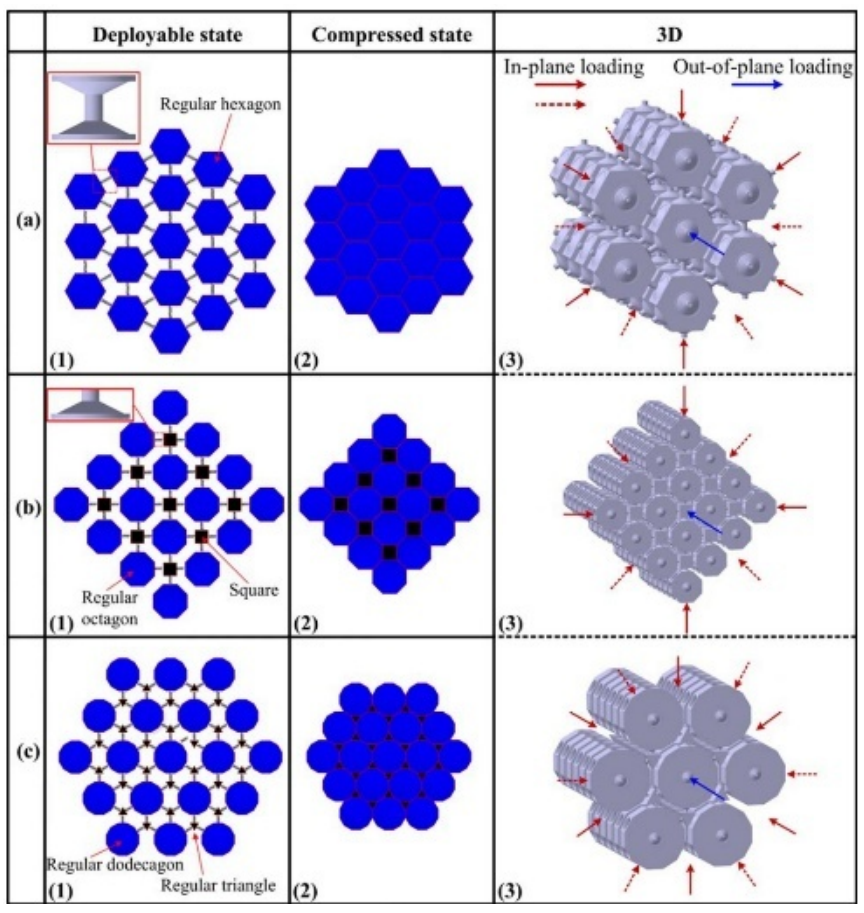


DOI 10.1088/1361-665X/ad97fe

Figure 4 (Score: 0.5406) (Rerank: 0.2072)

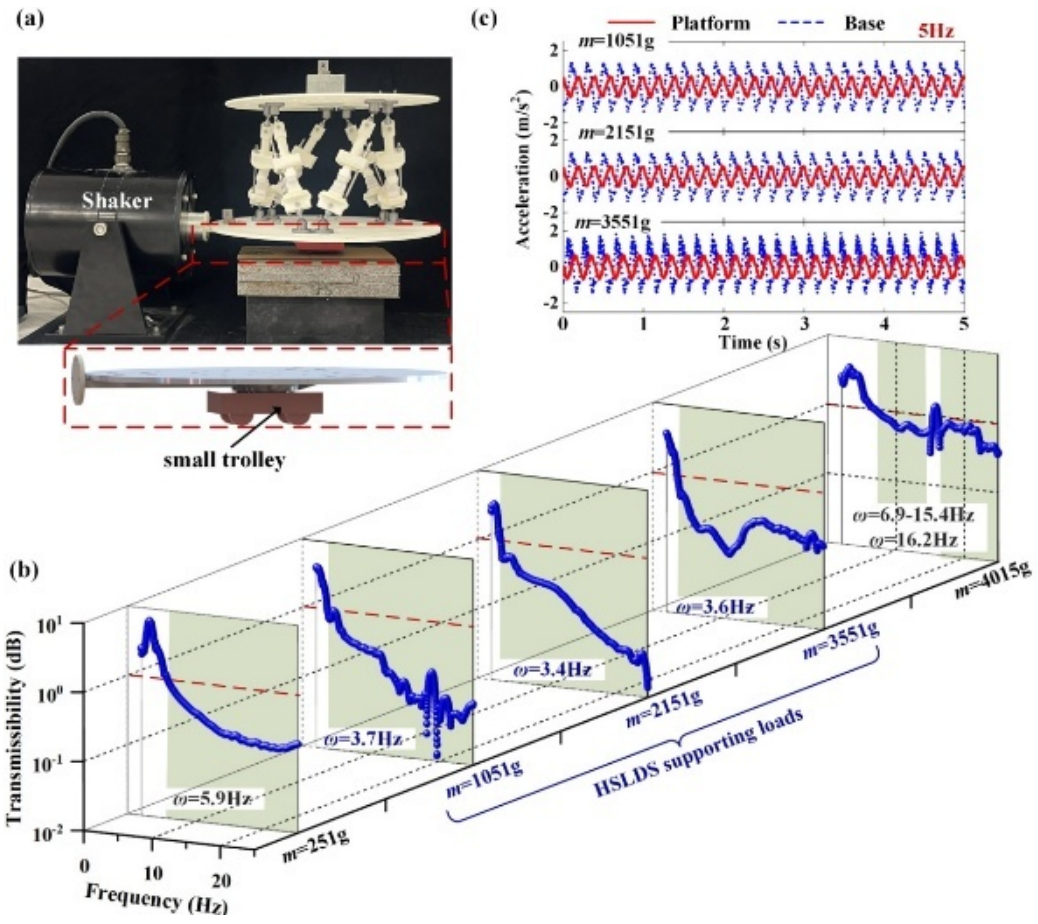


DOI 10.1016/j.engstruct.2025.119890

**Comprehensive Analysis**

**1. Introduction**

Negative stiffness metamaterials exhibit unconventional mechanical behavior, characterized by negative effective stiffness or damping, which enables superior vibration isolation and energy dissipation. The underlying microstructural mechanisms—such as geometric configurations, piezoelectric interactions, and

airflow dynamics—play a critical role in harnessing these properties for practical applications. However, challenges in design and fabrication, particularly in maintaining structural stability while achieving desired dynamic responses, remain significant. This response synthesizes insights from four image summaries to elucidate these mechanisms and challenges.

## 1. Introduction

### Image 1

This image highlights microstructural mechanisms enabling negative stiffness in metamaterials for vibration control. Figure 16(a) illustrates how negative stiffness dampers enhance conventional damping by introducing energy-dissipating elements, while Figure 16(b) shows their application in suppressing wide-range vibrations through stiffness modulation. Figure 16(c) presents quasi-zero stiffness (QZS) materials, which exhibit near-zero stiffness at certain frequencies, enabling low-frequency filtering. These designs underscore the importance of tailored microstructures—combining positive and negative stiffness elements—to achieve specific dynamic performance goals. The image also hints at design challenges, such as balancing structural stability with desired responses, which are critical for practical implementation.

### Image 2

This image explores how microstructural features—specifically the presence or absence of orifices in disk structures—affect negative stiffness (NS) and viscoelastic behavior. Removing orifices increases enclosed air volume, raising cavity pressure under compression, which enhances energy dissipation and NS effects. Experiments show larger hysteresis loops when orifices are absent, indicating greater energy absorption. Conversely, orifices reduce damping (lower hysteresis) while maintaining smooth airflow, highlighting trade-offs in design. The findings emphasize tunability for vibration isolation but also reveal challenges in balancing stability (e.g., pressure fluctuations) with performance.

### Image 3

This image illustrates three microstructural configurations of multidirectional negative stiffness (NS) metamaterials—deployable, compressed, and 3D forms—demonstrating tunable NS properties in-plane and out-of-plane. These designs enable unconventional mechanical behavior, such as negative effective stiffness, by leveraging geometric transformations and structural configurations. The schematics highlight how such microarchitectures can be harnessed for vibration isolation by counteracting vibrations. However, challenges in fabrication, including maintaining structural stability and precise control over dynamic responses, are evident.

**Image 4**

This image depicts a vibration isolation test setup using a device labeled 'MBI' on a trolley, excited by a shaker. Acceleration sensors measure vibrations, showing nearly complete isolation in the High-Stiffness Low-Damping Spring (HSLDS) region across various masses (1051g–4051g). Results confirm significant vibration reduction (~56–63% at 5 Hz) due to NS/metamaterial mechanisms. The findings demonstrate how microstructural designs harness NS/damping for effective vibration isolation, though challenges in fabrication and stability remain unaddressed here.

## 3. Conclusion

The image summaries collectively elucidate the microstructural mechanisms enabling negative stiffness in metamaterials, including geometric configurations, airflow dynamics, and piezoelectric interactions. These mechanisms are harnessed for vibration isolation by counteracting positive stiffness, enhancing energy dissipation, and enabling active control. However, challenges in design and fabrication—particularly maintaining structural stability while achieving desired dynamic responses—remain significant. Future research should focus on optimizing microstructural designs to balance performance and stability, ensuring practical applicability of NS metamaterials in vibration isolation systems.

**Main Insights**:

**Tunable Microstructures**: Geometric and material innovations enable tailored NS properties for broad applicability.

**Energy Harvesting**: Piezoelectric integration enhances functionality but complicates stability.

**Trade-offs in Design**: Flow dynamics and orifice configurations highlight the need for careful optimization.

**Fabrication Challenges**: Precision and stability remain critical barriers to practical implementation.

These findings underscore the potential of NS metamaterials but also emphasize the need for further research to address design and fabrication limitations.


\end{document}